\documentclass[preprint,12pt]{elsarticle}
\usepackage{graphicx}
\usepackage{pdfpages}
\usepackage{amsmath,amssymb}
\usepackage{siunitx}
\usepackage{xcolor}
\usepackage{lineno}
\usepackage[T1]{fontenc}
\usepackage{hyperref}
\graphicspath{{dados/}}
\modulolinenumbers[5]

\journal{Photoacoustics}

\begin{document}

\begin{frontmatter}

\title{An STM32-based device to control and process optical and acoustic signals: application to photoacoustic spectroscopy}

\author[inst1]{Lucas Arruda Silva}
\author[inst1]{Leoncio de Mello}
\author[inst2]{Gustavo Vinicius Bassi Lukasievicz}
\author[inst2]{Leandro Silva Herculano}
\author[inst3]{Luis Carlos Malacarne}
\author[inst3]{Mauro Luciano Baesso}
\author[inst1]{Marcio Nakaura}
\author[inst1]{Marcelo Sandrini}
\author[inst1]{Marcos Paulo Belan\c{c}on\corref{cor1}}
\ead{marcosbelancon@utfpr.edu.br}

\cortext[cor1]{Corresponding author.}

\address[inst1]{Universidade Tecnológica Federal do Paraná, Pato Branco, Brazil}
\address[inst2]{Universidade Tecnológica Federal do Paraná, Medianeira, Brazil}
\address[inst3]{Universidade Estadual de Maringá, Maringá, Brazil}

\begin{abstract}
We describe a photoacoustic instrument in which a single STM32 microcontroller board modulates a diode laser, digitises an optical reference (OPT101 photodiode, 200~kS/s) and reads a digital MEMS microphone (INMP441, I2S, 48~kHz) with a common time base, so that no external lock-in amplifier, function generator or chopper controller is needed. Demodulation, frequency sweeps with an adaptive time constant, calibration and model fitting run in an open-source desktop application. The response of the microphone and cell is calibrated with two thermally thick metals, whose ratio is flat within 0.9~dB and $3^\circ$ rms from 2~Hz to 3.8~kHz. The normalised signal is stable to 0.025~\% and its phase to 0.01--0.03$^\circ$ in 1~s at 10--100~Hz, and the signal-to-noise ratio is 50--60~dB between 5 and 300~Hz. Because the same board also drives a mechanical chopper, the instrument can check its own light modulation: the microphone confirms the OPT101 within 1.5~\% and $1.4^\circ$, and the laser driver is flat within 5~\% up to 1.4~kHz. Thick metals not used in the calibration follow $f^{-1}$ with $n=0.98$--1.03, thin foils show the thermally thin--thick transition near $\alpha/(\pi l^2)$, a Pt foil in an open cell shows the change from diffusion to thermoelastic bending in a single sweep, and films of a few minutes of deposition are ordered by their phase.
\end{abstract}

\begin{highlights}
\item One STM32 board modulates the laser and reads optical and acoustic channels.
\item Two thick metal references calibrate the cell from 2~Hz to 3.8~kHz.
\item Normalised signal stable to 0.025~\% and phase to 0.01--0.03$^\circ$ in 1~s.
\item The instrument checks its own light modulation with a chopper it drives.
\item Thin--thick transition, open-cell bending and thin films in single sweeps.
\end{highlights}


\end{frontmatter}

% \linenumbers % on for journal review

\section{Introduction}
\label{sec:intro}

Photoacoustic and photothermal techniques measure the heat generated in a sample by modulated light~\cite{Rosencwaig1976,McDonald1978,Vargas1988,Haisch2012,Bento2022}. For a solid in a closed gas cell, the Rosencwaig--Gersho model relates the amplitude and phase of the acoustic signal to the optical absorption and to the thermal diffusion length $\mu=\sqrt{\alpha/\pi f}$, so that a sweep of the modulation frequency $f$ probes the sample at different depths~\cite{Rosencwaig1976,Mandelis1979}. This is the basis of measurements of thermal diffusivity~\cite{Calderon1998,Perondi1987,BalderasLopez2001}, of the open photoacoustic cell (OPC)~\cite{Marquezini1991} and of the characterisation of coatings and two-layer systems~\cite{Fernelius1980,Mansanares1990,Tominaga1988,Pichardo2001}. The interpretation relies on the shape of the frequency response, and is affected by effects beyond the one-dimensional thermal piston: thermoelastic bending and drum-like vibration of the sample~\cite{Rousset1983,Charpentier1982}, lateral heat flow when $\mu$ approaches the size of the beam or of the cell~\cite{Quimby1979,Chow1980}, and the acoustic response of the cell itself~\cite{Aamodt1977,Miklos2001}.

A conventional setup combines a modulated source (a mechanical chopper with its controller, or a modulated laser driven by a function generator), a microphone with a preamplifier, an analogue lock-in amplifier and a computer. Each of these instruments is usually a separate box, and the optical power is often not recorded together with the acoustic signal. Several groups have simplified this chain: a computer sound card used as a two-phase lock-in amplifier~\cite{Rabasovic2009}, a dedicated portable lock-in amplifier for photoacoustics~\cite{OrtegaRobles2018}, MEMS microphones with digital I2S output read by a microcontroller for gas sensing~\cite{Bruhns2014}, and open-source digital lock-in amplifiers~\cite{Harvie2023}. To our knowledge, none of them combines the modulation of the source, an optical reference and the acoustic detection on one board with a common time base.

Here we describe an instrument in which one microcontroller board does all three tasks with a common time base: it modulates the laser (or drives a mechanical chopper and regulates its speed), digitises an optical reference that samples the beam, and reads a digital MEMS microphone fixed to a small photoacoustic cell. Both channels are demodulated in software, and the acoustic signal is always normalised by the optical one, which removes the response of the laser driver and slow fluctuations of the laser power. We show how the response of the microphone and cell is calibrated with two thermally thick references, characterise the noise and stability of the normalised signal, and use the chopper driven by the same board to verify the optical reference. We then test the instrument on cases with a known physical answer: thick metals that were not used in the calibration, the transition from thermally thin to thick foils, foils in the open-cell configuration, films on a metal substrate and a polymer. The firmware, the software and the data are open source~\cite{SOIrepo}.

\section{Instrument}
\label{sec:instrument}

\subsection{Overview and hardware}

\begin{figure}[!htbp]
  \centering
  \includegraphics[width=\textwidth]{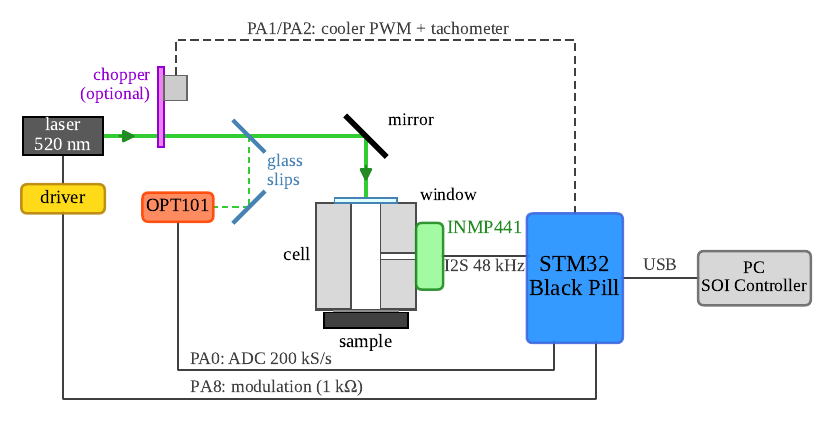}
  \caption{Overview of the system (schematic, not to scale). The beam of the diode laser, optionally modulated by the mechanical chopper, is folded down by a mirror onto the window of the photoacoustic cell, and the sample closes the cell from below. A small fraction of the beam, reflected by two glass slips in series, reaches the optical reference (OPT101). The STM32 board modulates the laser driver (PA8), digitises the OPT101 (PA0), reads the INMP441 microphone (I2S), drives and reads the chopper cooler (PA1/PA2) and sends both data streams to the computer over USB.}
  \label{fig:system}
\end{figure}

\begin{figure}[!htbp]
  \centering
  \includegraphics[width=0.45\textwidth]{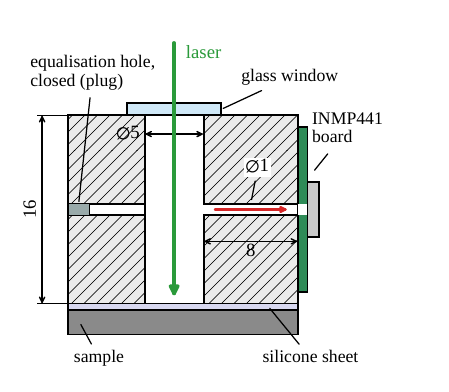}
  \caption{Cross section of the photoacoustic cell (V2). The beam enters through the glass window and is absorbed by the sample, which closes the chamber (\o 5~mm, 16~mm long) on a silicone sheet (conventional configuration; in the OPC configuration the foil is attached with double-sided tape). The pressure wave reaches the MEMS microphone (INMP441) through a side channel 1~mm in diameter and 8~mm long; an equalisation hole on the opposite side is closed during the measurements. Dimensions in mm; other proportions are schematic.}
  \label{fig:cell}
\end{figure}

The instrument is a dual-channel lock-in photoacoustic spectrometer built around a single low-cost microcontroller board (WeAct Black Pill with an STM32F411, ARM Cortex-M4F clocked at 84~MHz; the same firmware runs on the pin-compatible STM32F401). Figure~\ref{fig:system} shows the system. The board performs three tasks simultaneously: (i)~it modulates the excitation laser (a low-cost diode module, 520~nm here) through a driver stage, with a 50~\% square wave from 0.1 to 5000~Hz; (ii)~it digitises the optical intensity with a photodiode (OPT101) that samples the beam, at 200~kS/s by DMA, storing the laser state in the same data word; and (iii)~it digitises the acoustic signal with a digital MEMS microphone (INMP441, I2S, 48~kHz, 24~bits) fixed to the photoacoustic cell. Both channels share a common time base, and both streams are sent to a computer over a single USB~2.0 full-speed link, where all demodulation and analysis are performed in software. No external lock-in amplifier, function generator or oscilloscope is needed. Photoacoustic measurements of solids~\cite{Rosencwaig1976,Vargas1988,Haisch2012} usually rely on an analogue lock-in amplifier; earlier portable setups replaced it by a computer sound card or by a dedicated circuit~\cite{Rabasovic2009,OrtegaRobles2018}, and MEMS microphones with digital I2S output have been used in photoacoustic gas spectroscopy~\cite{Bruhns2014}. The cell is a small cylindrical chamber (16~mm long, 5~mm in diameter, $\approx$0.31~cm$^3$) closed by a thin glass window (Fig.~\ref{fig:cell}); the sample closes the cell opposite to the window (the arrangement with the light entering through the window, onto the face of the sample that closes the chamber, is called here the conventional configuration), and the microphone is coupled to the chamber through a side channel 1~mm in diameter and 8~mm long. Hardware details are given in the Supplementary Material.

\subsection{Firmware and software}
\label{sec:firmware}

The firmware is written in C with the STM32Cube HAL and the ST USB Device library. Every ADC sample is sent to the computer together with the laser state, in CRC-protected packets with sequence numbers, so that the amount of averaging is chosen in software. Phase synchronisation between the channels is obtained by starting the modulation timer at the beginning of an I2S frame and sending the frame index to the computer: both lock-in amplifiers use the rising edge of the laser as phase origin, and interrupt latency does not enter the measured phase.

The instrument is operated from a desktop application (SOI Controller, Python) that configures the board, runs the two lock-in amplifiers, executes automatic measurement sequences (frequency, power and time sweeps), calibrates the microphone and cell, fits models to the data and stores every measurement as a text file with a self-describing header. When no board is connected, a simulated signal source with the same data path allows the software to be tested without hardware. The firmware, the application, the documentation and the example data are open source (GPL-3.0)~\cite{SOIrepo}.

\subsection{Modulation by an external mechanical chopper}
\label{sec:chopper}

Besides the electronic modulation of the laser, the instrument can work with the beam modulated outside the board, with the source on continuously. The OPT101 sees the beam after the modulator, and a digital phase-locked loop running on the OPT101 signal provides the reference for both lock-in amplifiers. The modulator can be a perforated disc on a PC cooler whose speed is regulated in closed loop by the board itself, so no external chopper controller is needed; the disc, the speed control and its stability are described in the Supplementary Material. In this work the chopper is used only to diagnose the direct modulation (Sec.~\ref{sec:selfdiag}).

\section{Methods}
\label{sec:methods}

\subsection{Digital lock-in detection}
\label{sec:lockin}

Both channels are demodulated by software lock-in amplifiers~\cite{Harvie2023} with a two-pole low-pass filter of time constant $\tau$, a reference phase-locked to the laser state bit in the optical channel and a numerical reference derived from the I2S sample index in the acoustic channel. The quantities used in all the analyses are
\begin{equation}
S(f)=\frac{R_\mathrm{mic}(f)}{R_\mathrm{opt}(f)},\qquad \Delta\phi(f)=\phi_\mathrm{mic}(f)-\phi_\mathrm{opt}(f),
\label{eq:S}
\end{equation}
that is, the photoacoustic signal normalised by the optical power and its phase relative to the light. This normalisation cancels, to first order, slow fluctuations of the laser power and errors of the common reference. The signal-to-noise ratio of each point is estimated from the fluctuation of the lock-in output (details in the Supplementary Material).

\subsection{Frequency sweeps and adaptive time constant}
\label{sec:sweeps}

A frequency sweep sets the modulation frequency to each value of a logarithmic (or linear) grid, waits and averages the lock-in output. Multiples of 60~Hz and bands of known acoustic noise sources are moved or excluded, a warm-up period precedes the first point, and repetitions are combined by the point-wise median. In the adaptive mode the time constant at each point is chosen from the measured fluctuation of $S$ to reach a target precision (default 2~\%), which gives the precision of a fixed time constant in about half of the time.

\subsection{Microphone and cell calibration}
\label{sec:calibration}

\begin{figure}[!htbp]
  \centering
  \includegraphics[width=\textwidth]{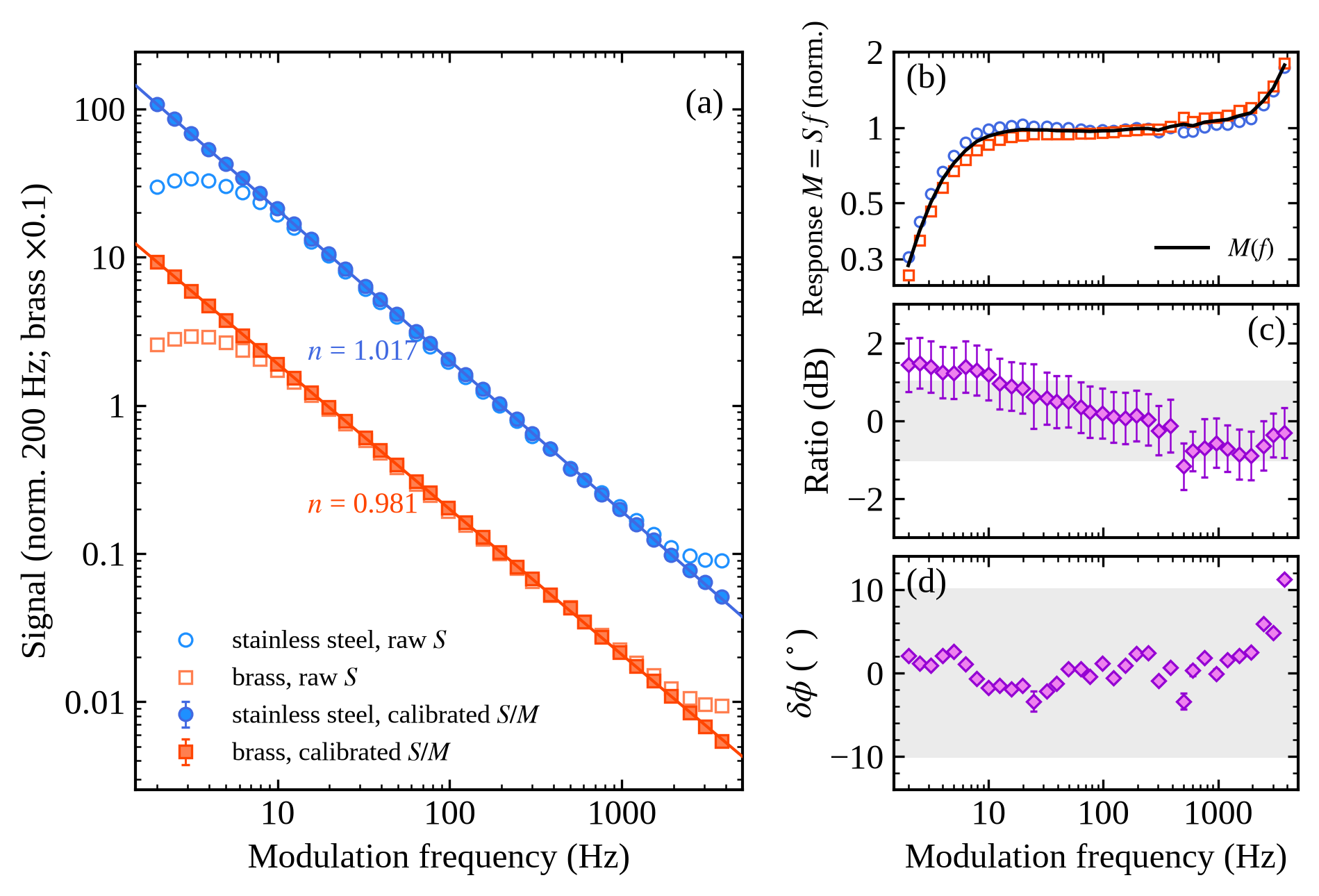}
  \caption{Microphone and cell calibration: stainless steel 2.90~mm and brass 6.50~mm, medians of three sweeps. (a)~Raw $S$ (open) and calibrated $S/M$ (filled), normalised at 200~Hz (brass $\times$0.1), with power-law fits $S\propto f^{-n}$ between 10~Hz and 3.8~kHz. (b)~$S\,f$ of each reference (symbols) and their geometric mean $M(f)$ (line). (c,d)~Ratio stainless steel/brass in amplitude and phase; grey bands: $\pm1$~dB and $\pm10^\circ$.}
  \label{fig:cal_main}
\end{figure}

The measured signal is the product of the response of the sample and the response $H(f)$ of the microphone and cell. For opaque, thermally thick samples $S\propto H(f)\,f^{-n}$ with $n=1$. Instead of dividing by a single reference of known response, such as carbon black~\cite{Rosencwaig1977,BalderasLopez2001}, we calibrate $H(f)$ with two reference samples of different thermal diffusivity measured in the same cell assembly: in their ratio $H(f)$ cancels, which verifies without any theoretical curve that both samples are in the expected regime, and the geometric mean of their signals gives the calibration function $M(f)$. The calibrated data are $S/M(f)$ and $\Delta\phi-\phi_\mathrm{sys}$. The calibration is valid only for its \emph{assembly} of the cell (window, sealing and microphone) and must be repeated whenever the cell is reassembled. Placing another sample on the same assembly changes the response by up to 5--11~\% below 30~Hz and the phase by 1--3.5$^\circ$ (Supplementary Fig.~S1); this placement uncertainty, not the calibration, limits the comparison between samples at low frequency. The data shown here were taken in two assemblies of the cell, each calibrated with stainless steel (2.90~mm) and brass (6.50~mm) in sweeps from 2 to 4757~Hz (35 points, adaptive $\tau$): in the first the ratio of the two references is constant within 0.9~dB rms and $3^\circ$ rms over the whole range (3.4 decades, Fig.~\ref{fig:cal_main}), and in the second within 0.27~dB rms and $2.3^\circ$ rms. The two calibrations differ by 2.5~\% rms in $M$ but by 5.7$^\circ$ rms (up to 17$^\circ$) in $\phi_\mathrm{sys}$, which shows why each assembly must be calibrated. The last point (4757~Hz) lies on the flank of the resonance of the microphone channel, where the calibrated phase of all the samples drops by 10--15$^\circ$ and a sample placed again changes by 25~\%; the data are therefore shown from 2~Hz to 3.8~kHz.

\subsection{Models fitted to the data}
\label{sec:models}

The calibrated amplitude can be fitted with a power law $S\propto f^{-n}$ (the Rosencwaig--Gersho result for an opaque, thermally thick sample is $n=1$~\cite{Rosencwaig1976,McDonald1978,Vargas1988}) and, when the data require it, with two power laws joined at a break frequency. Thermal-diffusion, thermoelastic-bending~\cite{Perondi1987} and cell-resonance~\cite{Miklos2001} models are also available (Supplementary Material).

\subsection{Noise and stability}

The stability of $S$ is characterised by the Allan deviation~\cite{Allan1966,Werle1993} of time series of $S$ acquired at fixed frequency and fixed laser power, and the noise floor by the lock-in amplitude measured with the laser off (PWM 0~\%). The noise measurements were made with the building occupied, at 10, 100 and 1000~Hz: 20~min with the laser modulated and the beam blocked, and 10~min with the laser off, with $\tau=1$~s and one point per second. A 20-min series at 4757~Hz was added, and the background was measured over the whole frequency grid (2--4664~Hz, adaptive $\tau$) with the laser modulated and the beam blocked before the cell.

\section{Results and discussion}
\label{sec:results}

All the results below were obtained with cell V2, direct modulation of the laser (PWM 100~\%) and frequency sweeps from 2~Hz to 3.8~kHz, except the self-diagnosis of Sec.~\ref{sec:selfdiag}, which also uses the chopper. Because the fraction of the beam seen by the OPT101 changes with the alignment, the absolute level of $S$ is not compared between samples: only the spectral shape and the phase are.

For orientation, Table~\ref{tab:levels} gives the amplitude of the microphone signal in each measurement, converted to an acoustic pressure with the nominal sensitivity of the INMP441 ($-26$~dBFS for 1~Pa rms, $\pm1$~dB). These values include the response of the cell and of the microphone channel and depend on the alignment, so they indicate orders of magnitude only. In the conventional configuration the signal at $\sim$200~Hz is 70--180~mPa (71--79~dB SPL) for all the samples, 47--56~dB above the background measured with the beam blocked (0.3~mPa). In the OPC configuration the heat has to cross the sample: the thin aluminium foil still gives a signal comparable to the conventional configuration, whereas the 0.40~mm Ti foil gives 9~mPa at 200~Hz, 15 times less than stainless steel in the conventional configuration, and 0.24~mPa at 1~kHz, only three times the background.

\begin{table}[!htbp]
  \centering
  \caption{Amplitude of the photoacoustic signal (raw, without calibration) converted to acoustic pressure at the microphone with the nominal sensitivity of the INMP441, in mPa rms, at the grid frequencies closest to 20~Hz, 200~Hz and 1~kHz (19.5--19.7, 189--195 and 936--980~Hz). Medians of three sweeps; Conv.: conventional configuration (light through the window); OPC: open photoacoustic cell. Orders of magnitude only (see text).}
  \label{tab:levels}
  \begin{tabular}{llrrr}
    \hline
    Sample & Mode & 20~Hz & 200~Hz & 1~kHz \\
    \hline
    Stainless steel 2.90~mm & Conv. & 1300 & 140 & 30 \\
    Brass 6.50~mm & Conv. & 750 & 79 & 18 \\
    Al 18.40~mm & Conv. & 820 & 80 & 18 \\
    Ni 10~mm & Conv. & 750 & 70 & 14 \\
    Stainless steel 0.50~mm & Conv. & 870 & 100 & 20 \\
    Ti 0.40~mm & Conv. & 1400 & 180 & 39 \\
    Pt 0.35~mm on acrylic & Conv. & 1400 & 79 & 19 \\
    Black acrylic & Conv. & 1700 & 75 & 9.6 \\
    Films on stainless steel (2--10~min) & Conv. & 1400 & 150--170 & 33--45 \\
    Pt 0.35~mm & OPC & 1000 & 37 & 7.5 \\
    Aluminium foil & OPC & 4700 & 210 & 24 \\
    Ti 0.40~mm & OPC & 700 & 8.8 & 0.24 \\
    Background (beam blocked) & -- & 1.6 & 0.30 & 0.08 \\
    \hline
  \end{tabular}
\end{table}

\subsection{Calibration of the microphone and cell}
\label{sec:res_cal}

Figure~\ref{fig:cal_main} shows the calibration used for the samples of the first assembly. The raw signals of stainless steel (2.90~mm) and brass (6.50~mm) depart from $f^{-1}$ in the same way: they are flattened below $\sim$10~Hz by the high-pass response of the microphone and of the sealing of the sample and rise above 1~kHz towards the resonance of the side channel that couples the microphone to the chamber (Fig.~\ref{fig:cal_main}b; estimated at 5.9--6.0~kHz, Supplementary Material). For a sample that follows $f^{-1}$ the product $S\,f$ is flat, so the geometric mean $M(f)$ of the two $S\,f$ curves is directly the response that the calibration divides out. Since both references are thermally thick over the whole range ($\mu<l/2$ above 1~Hz for brass and above $\sim$2~Hz for stainless steel), their ratio must be constant, and it is: within 0.9~dB and $3^\circ$ rms over 3.4 decades (Fig.~\ref{fig:cal_main}c,d). After dividing by $M(f)$, both follow a single power law with $n=1.017$ and 0.981 between 10~Hz and 3.8~kHz (Fig.~\ref{fig:cal_main}a). The same procedure in the second assembly gave a ratio flat within 0.27~dB and $2.3^\circ$ rms. The two calibrations differ by only 2.5~\% rms in amplitude but by 5.7$^\circ$ rms in phase, and five successive placements of the same stainless-steel sample change the shape of $S$ by 0.7~\% between 0.1 and 1~kHz but by 5--11~\% below 30~Hz, and the phase by 1--3.5$^\circ$ (Supplementary Fig.~S1). The low-frequency response therefore depends on how the sample seats on the cell: the calibration has to be repeated for every assembly of the cell, which costs two sweeps of a few minutes each, and differences between samples below $\sim$30~Hz are meaningful only beyond the placement uncertainty.

\subsection{Noise and stability}
\label{sec:res_noise}

\begin{figure}[!htbp]
  \centering
  \includegraphics[width=\textwidth]{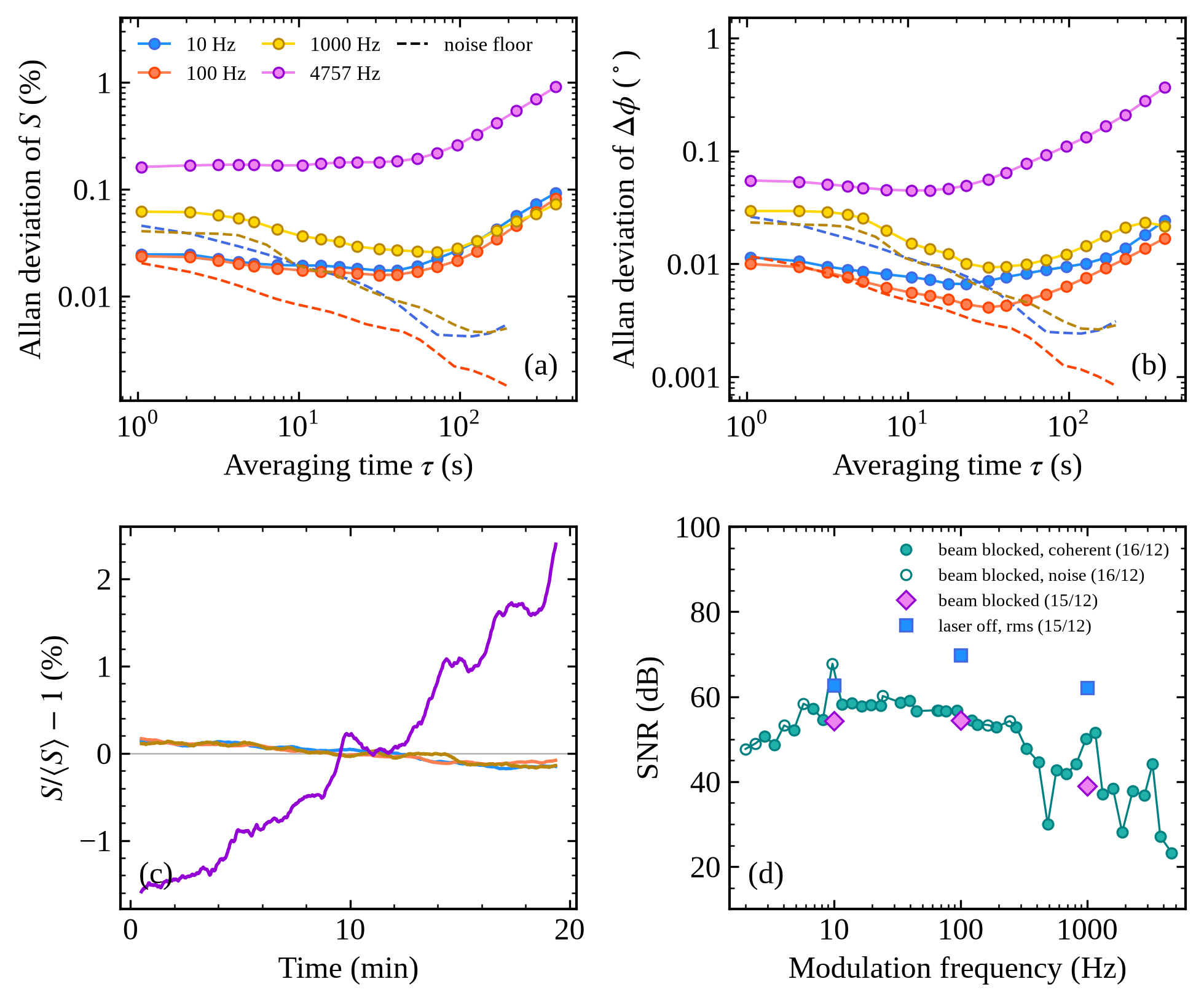}
  \caption{Noise and stability, stainless steel 2.90~mm, direct modulation, $\tau=1$~s, one point per second, 20~min per frequency (10, 100, 1000 and 4757~Hz). (a)~Allan deviation of $S$ (symbols) and noise floor with the laser off, relative to the signal (dashed). (b)~Same for the phase $\Delta\phi$. (c)~$S$ relative to its mean (1-min moving average). (d)~Signal-to-noise ratio: signal of stainless steel over the background with the laser modulated and the beam stopped before the cell (filled: phase-stable background, open: noise-dominated), and over the floor with the laser off.}
  \label{fig:noise}
\end{figure}

With the sample in place and the laser modulated at fixed frequency, the Allan deviation of $S$ is 0.025~\% at 1~s at 10 and 100~Hz and 0.06~\% at 1~kHz, and decreases to a minimum of 0.016--0.026~\% at 30--70~s (Fig.~\ref{fig:noise}a); the phase is stable to 0.01--0.03$^\circ$ at 1~s (0.05$^\circ$ at 4757~Hz; Fig.~\ref{fig:noise}b). At 1~s the stability is close to the acoustic noise floor measured with the laser off, so the short-term precision is set by the microphone and the room, not by the optical normalisation. Beyond $\sim$40~s a slow common drift of $-0.3$~\% in 20~min appears at the three frequencies (Fig.~\ref{fig:noise}c), which suggests a slow warming of the sample or of the cell rather than a frequency-dependent effect. At 4757~Hz, on the flank of the channel resonance, the short-term deviation is larger (0.16~\%) and $S$ drifts by 4~\% in 20~min (microphone $+2.8$~\%, OPT101 $-1.3$~\%), consistent with a small shift of the resonance with the air temperature; this is why the data are cut at 3.8~kHz. Over the whole frequency range, the signal of stainless steel is 50--60~dB above the background measured with the beam stopped before the cell between 5 and 300~Hz, 30--50~dB between 0.4 and 3~kHz and 23--27~dB at 3.8--4.7~kHz (Fig.~\ref{fig:noise}d). This background was measured with the laser modulated as usual and the beam stopped by a thick aluminium block in front of the cell, while the OPT101 still sees the beam. Above $\sim$10~Hz it has a stable phase, so it is a pickup at the modulation frequency that does not come from light absorbed by the sample; the most likely path is electrical noise from the current pulses of the laser driver reaching the board. It amounts to 4--7~\% of the signal at 3.8--4.7~kHz and is the main limitation above 3~kHz. It could be reduced with a dedicated driver circuit, in which the current pulses are filtered and shielded and the supply and ground of the laser are separated from those of the board (for example, with an optocoupler at the modulation input).

\subsection{Self-diagnosis of the light modulation}
\label{sec:selfdiag}

\begin{figure}[!htbp]
  \centering
  \includegraphics[width=\textwidth]{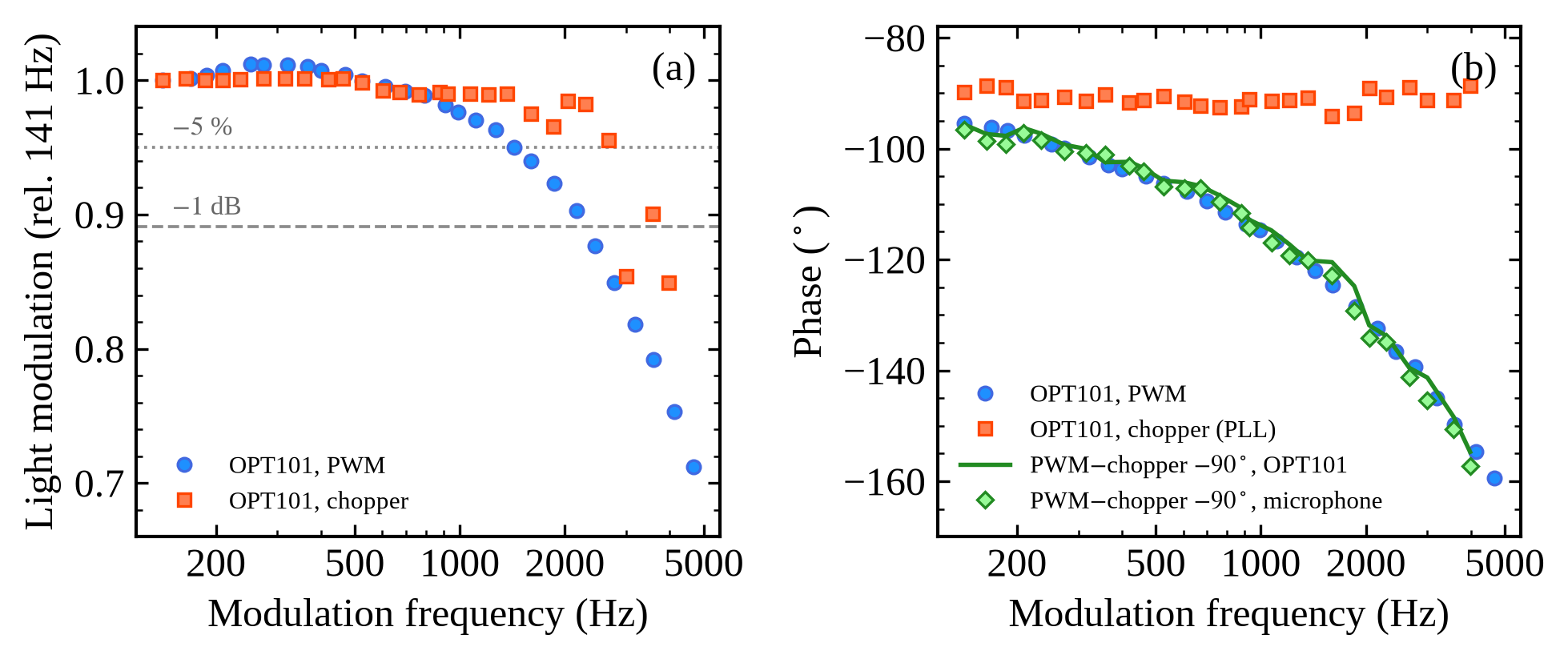}
  \caption{Self-diagnosis of the light modulation, stainless steel 2.90~mm, same placement, direct modulation (PWM) and mechanical chopper (10- and 50-hole rings), medians of three sweeps. (a)~Amplitude of the light modulation measured by the OPT101 in each mode, relative to 141~Hz; dotted and dashed lines: $-5$~\% (1.4~kHz) and $-1$~dB (2.3~kHz) of the direct modulation. (b)~Phase of the OPT101 relative to the drive signal in each mode, and PWM$-$chopper difference obtained from the OPT101 (line) and from the microphone (diamonds).}
  \label{fig:selfdiag}
\end{figure}

Normalising by the OPT101 assumes that the photodiode reports the modulation of the light that reaches the sample. The instrument can check this by itself, because it drives both the laser and the mechanical chopper (Sec.~\ref{sec:chopper}). With the chopper the laser is on continuously and the light is modulated by the disc; with direct modulation it is switched by the driver. The sample response is the same in both cases, so the ratio of the microphone signals in the two modes measures the ratio of the two light modulations without the OPT101. Figure~\ref{fig:selfdiag} shows the two modes on the same placement (stainless steel 2.90~mm, 141--4670~Hz with the 10- and 50-hole rings). The OPT101 shows that the directly modulated light is flat within 5~\% up to 1.4~kHz, falls by 1~dB at 2.3~kHz and by 22~\% at 3.8~kHz, and its phase falls by $64^\circ$ from 141~Hz to 4.7~kHz, from $-95^\circ$ to $-159^\circ$ relative to the rising edge of the drive signal, where the fundamental of a square wave that starts at that edge is already at $-90^\circ$ (Fig.~\ref{fig:selfdiag}b; with the chopper the reference is locked to the OPT101 itself). A semiconductor laser can be modulated directly up to the gigahertz range~\cite{LauYariv1985}, so a roll-off at a few kilohertz is set by the driver, whose modulation bandwidth and phase lag depend on its circuit~\cite{Libbrecht1993,Erickson2008}. The 5~kHz upper limit of the present firmware and the roll-off above $\sim$1.4~kHz are therefore not limits of the microcontroller: a hardware timer of the STM32 can modulate the laser at much higher frequencies, and the optical (200~kS/s, OPT101 bandwidth 14~kHz) and acoustic (48~kS/s) channels can follow the modulation up to about 10~kHz, provided that the diode-laser driver has an adequate bandwidth. The same driver curve appears in every sweep: in eight sweeps of different samples the OPT101 fell by 20--24~\% in amplitude and 58--61$^\circ$ in phase from 2~Hz to 3.8~kHz. With the chopper the OPT101 amplitude is flat within 1~\% up to 1.4~kHz; above $\sim$2~kHz the OPT101 and the microphone fall in the same proportion, by up to 15~\% (Supplementary Fig.~S3). The microphone ratio PWM/chopper follows the OPT101 ratio within 1.5~\% rms (4.8~\% at most; not shown) and, in phase, within $-1.4\pm1.1^\circ$ over the whole range (Fig.~\ref{fig:selfdiag}b), so the OPT101 reports the light modulation correctly and the normalisation of Eq.~\eqref{eq:S} removes the driver response. The same test gives, for any laser and driver, the frequency up to which the direct modulation is flat. The response also scales with the laser power: with the PWM duty from 40 to 100~\% in shuffled order (two passes, drift removed with a reference at 100~\%; the laser threshold is at 20--30~\%), $R_\mathrm{mic}\propto R_\mathrm{opt}^{\,1.01}$ at 3.8~kHz and $R_\mathrm{opt}^{\,1.06}$ at 203~Hz, reproducible in both passes, and $\Delta\phi$ stays within 0.8$^\circ$ while the OPT101 phase changes by up to 28$^\circ$ (Supplementary Fig.~S2). A nonlinearity of the OPT101 or of the ADC would appear at both frequencies, so the 6~\% excess at 203~Hz comes from the sample side, most likely from the mean heating under the beam, which grows with the power and weighs more at low frequency. The results that follow are all taken at 100~\%.

\subsection{Null test: thick metals}
\label{sec:res_metals}

\begin{figure}[!htbp]
  \centering
  \includegraphics[width=0.6\textwidth]{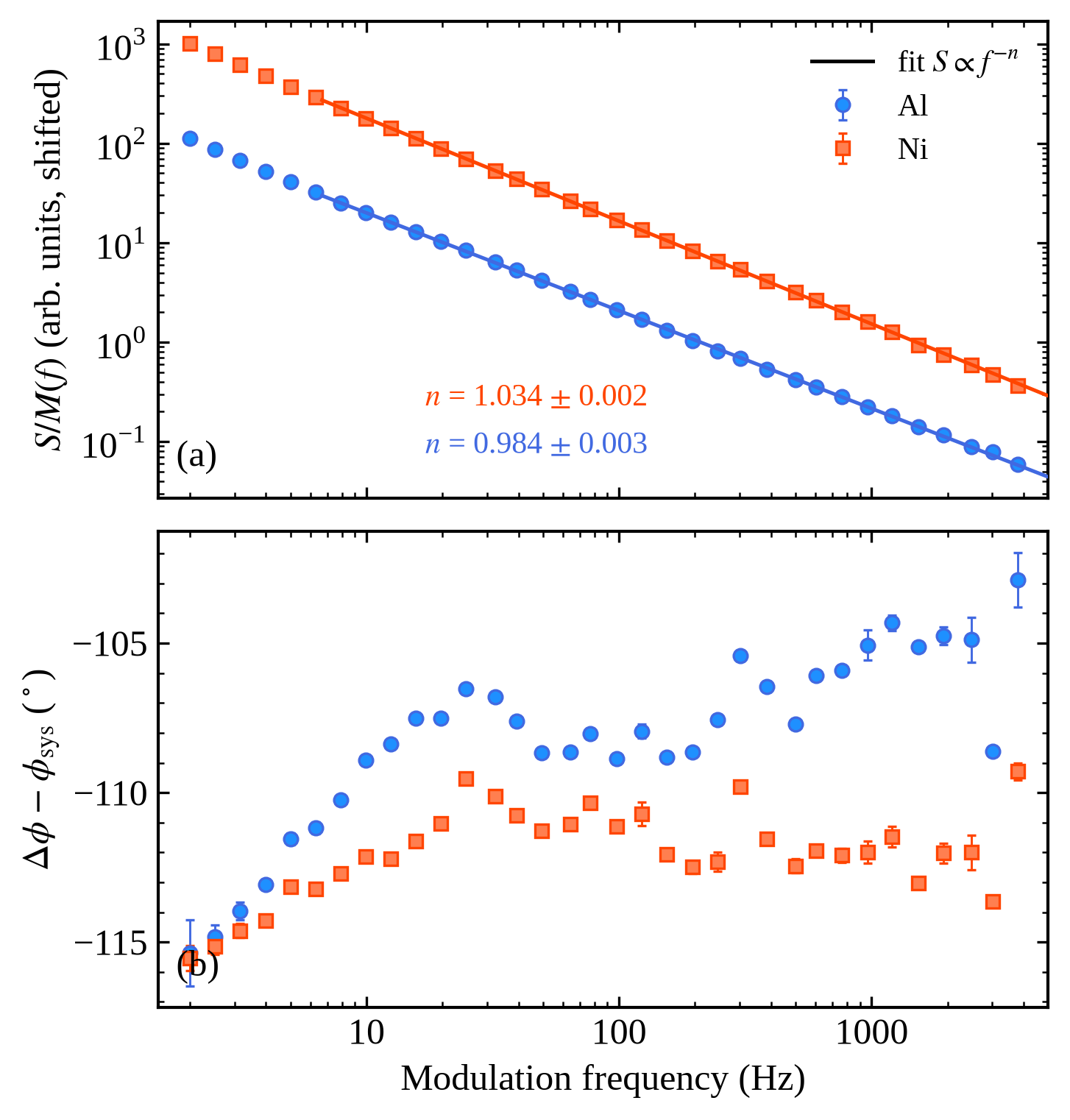}
  \caption{Null test: thermally thick metals not used in the calibration, Al 18.40~mm and Ni 10~mm, first assembly. (a)~Calibrated signal $S/M(f)$ (Ni shifted vertically) with power-law fits $S\propto f^{-n}$ (free $n$, 10--3800~Hz, weighted by the point uncertainties); the exponents are written in the colour of each sample. (b)~Phase $\Delta\phi-\phi_\mathrm{sys}$.}
  \label{fig:metals}
\end{figure}

The calibration assumes that the two references follow $f^{-1}$. Thick metals that were not used to build it test that assumption and the calibration itself. Aluminium (18.40~mm) and nickel (10~mm) follow single power laws with $n=0.984\pm0.003$ and $1.034\pm0.002$ between 10~Hz and 3.8~kHz, within 3--8~\% rms of $f^{-1}$ over three decades (Ni between $-14$ and $+11$~\% above 10~Hz), and their calibrated phase is constant within $6^\circ$ above 10~Hz (Fig.~\ref{fig:metals}). The largest deviations (up to +19~\% for Al near 3.8~kHz) appear where $M(f)$ rises fastest towards the channel resonance, so they reflect the limit of the calibration rather than the samples.

\subsection{Transition from thermally thin to thick}
\label{sec:res_thin}

\begin{figure}[!htbp]
  \centering
  \includegraphics[width=0.6\textwidth]{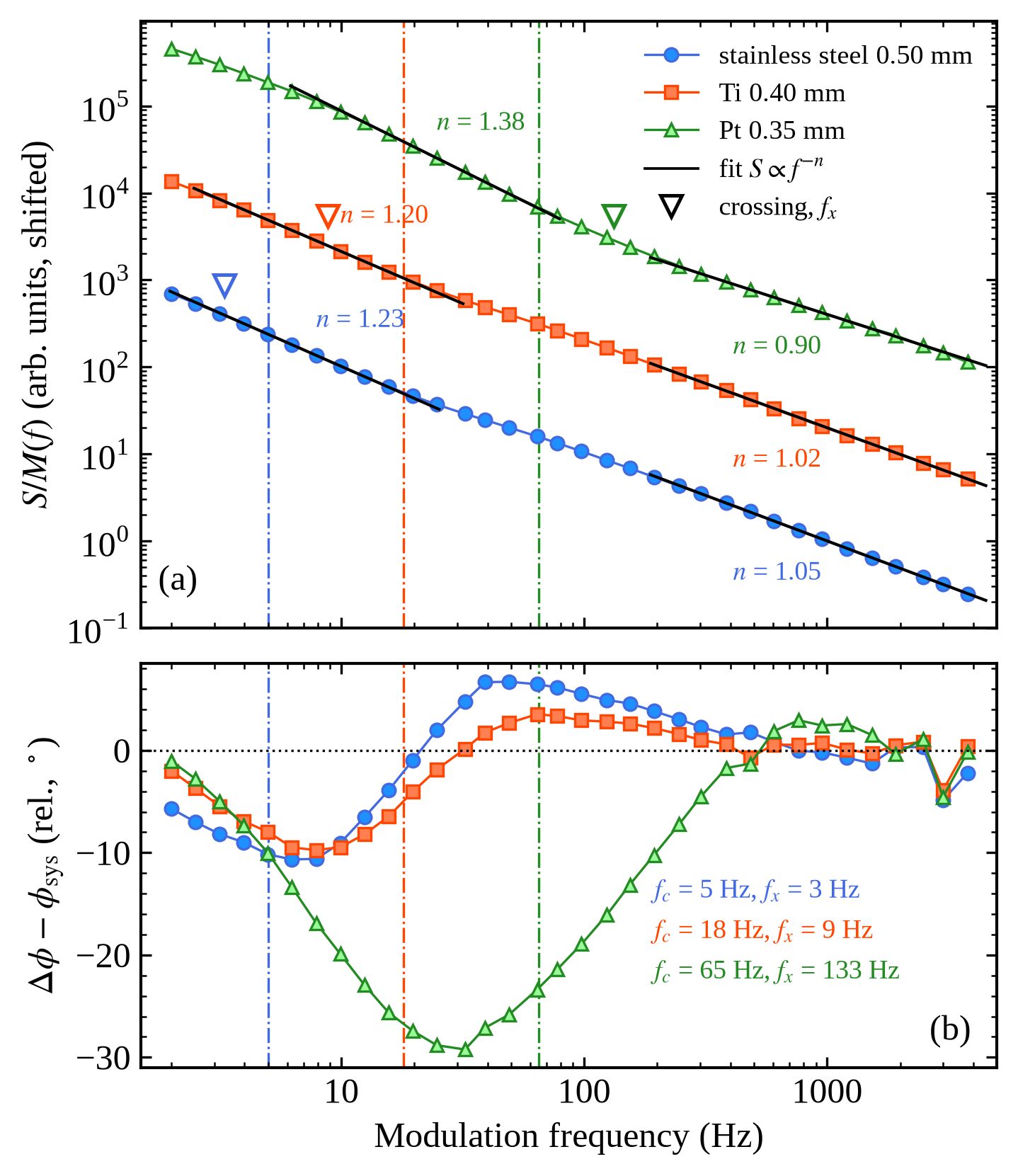}
  \caption{Transition from thermally thin to thick: stainless steel 0.50~mm, Ti 0.40~mm and Pt 0.35~mm resting on black acrylic, second assembly. (a)~Calibrated signal $S/M(f)$, shifted vertically, with power-law fits $S\propto f^{-n}$ below $f_c$ (within a factor 2 of the frequency of steepest descent) and above it (0.3--3~kHz); the exponents are written next to each line (statistical uncertainty $\le0.008$) and the triangles mark the crossing $f_x$ of the two fits. (b)~Phase $\Delta\phi-\phi_\mathrm{sys}$ referred to its mean between 0.3 and 3~kHz. Dash-dotted lines: calculated $f_c=\alpha/(\pi l^2)$.}
  \label{fig:thin}
\end{figure}

A foil of thickness $l$ is thermally thin at frequencies where $\mu>l$ and thick where $\mu<l$; the two regimes meet near $f_c=\alpha/(\pi l^2)$. In the thick regime $S\propto f^{-1}$; in the thin regime, on a backing of low effusivity such as black acrylic, the foil behaves as a lumped heat capacity and the signal falls faster, approaching $f^{-1.5}$~\cite{Rosencwaig1976}. Figure~\ref{fig:thin} shows three foils with $f_c$ spread over more than one decade: stainless steel 0.50~mm, Ti 0.40~mm and Pt 0.35~mm. Each changes slope near its own $f_c$: below $f_c$ the exponents are 1.23, 1.20 and 1.38, and above $\approx3$--$5f_c$ they return to 1.05, 1.02 and 0.90. The crossings of the two power laws ($f_x=3$, 9 and 133~Hz) follow the order of the calculated $f_c$ (5, 18 and 65~Hz, with literature values of $\alpha$~\cite{Martin1967,Mills2002,Touloukian1973} and the measured $l$) within a factor of two, because the change of slope is gradual, and the phase has a minimum near $f_c$ ($-11^\circ$ at 6~Hz for stainless steel, $-29^\circ$ at 32~Hz for Pt). The low-frequency exponents stay below 1.5 because the backing conducts part of the heat and because, for stainless steel and Ti, the range below $f_c$ is less than half a decade; Pt, with $f_c$ a decade above the first point, comes closest to the thin limit. The diffusivity of the Ti foil measured in the OPC configuration (Sec.~\ref{sec:res_opc}, $\alpha\approx9.3$~mm$^2$/s) is that of commercially pure Ti, which is the value used for its $f_c$. Below a few hertz $\mu$ becomes comparable to the radius of the chamber and heat escapes laterally to the clamped edge~\cite{Quimby1979,Chow1980}, so the one-dimensional model is not expected to hold there. The transition is a well-known prediction of the Rosencwaig--Gersho model and has been used to measure $\alpha$~\cite{Calderon1998}; here it is shown only as a test that the calibrated shape is correct over the whole range, without fitting $\alpha$.

\subsection{Open photoacoustic cell}
\label{sec:res_opc}

\begin{figure}[!htbp]
  \centering
  \includegraphics[width=0.6\textwidth]{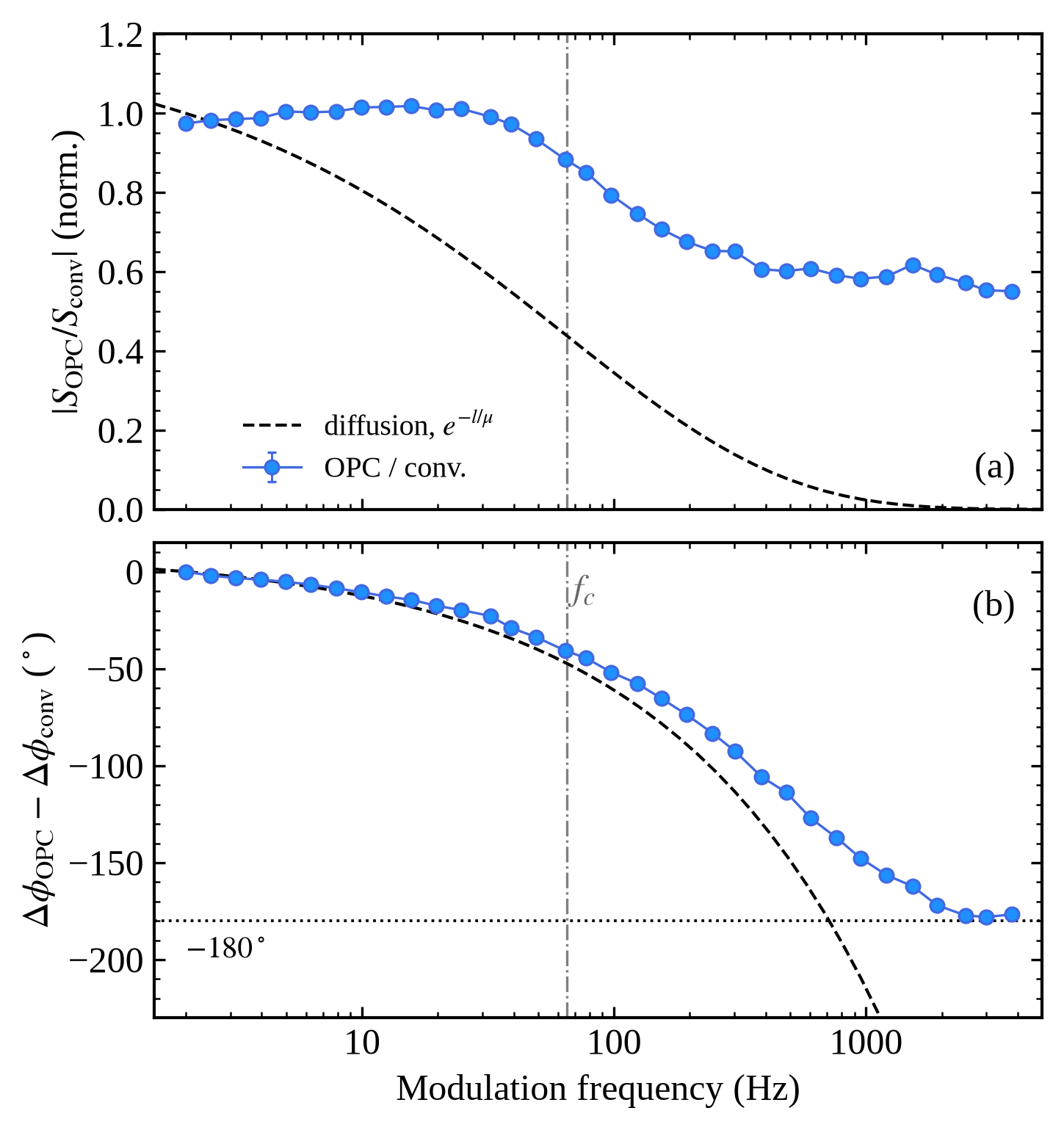}
  \caption{Pt foil (0.35~mm) in the open photoacoustic cell (OPC) relative to the same foil resting on black acrylic in the conventional configuration. (a)~$|S_\mathrm{OPC}/S_\mathrm{conv}|$, normalised to its mean between 2 and 20~Hz, and (b)~$\Delta\phi_\mathrm{OPC}-\Delta\phi_\mathrm{conv}$, referred to 2~Hz. Dashed: pure thermal diffusion through the foil, amplitude $e^{-l/\mu}$ and phase $-l/\mu$ with $l/\mu=\sqrt{f/f_c}$, referred to 2~Hz; dash-dotted: $f_c=65$~Hz.}
  \label{fig:opc}
\end{figure}

In the OPC configuration the light reaches the front of the foil and the microphone senses its rear face, so the signal includes the diffusion of heat through the foil~\cite{Marquezini1991,Perondi1987}. Dividing the OPC signal of the Pt foil by its signal in the conventional configuration cancels the response of the cell~\cite{BalderasLopez2001} (Fig.~\ref{fig:opc}). In all the OPC measurements the foil was attached to the cell with double-sided adhesive tape with a 5~mm hole and covered by a piece of glass. Up to $\approx f_c$ the phase follows the diffusion lag $-l/\mu$ ($-41^\circ$ at $f_c$, against $-47^\circ$ expected), and the amplitude decreases as expected for diffusion. Above $f_c$ the amplitude stops falling, at 0.55--0.6 of its low-frequency value instead of $e^{-l/\mu}\to0$, and the phase saturates at $-180^\circ$: the rear-surface signal is then dominated by the thermoelastic bending of the foil~\cite{Rousset1983,Charpentier1982,Perondi1987}, which has the opposite sign to the thermal piston. Both regimes and the change between them appear in a single sweep.

\begin{figure}[!htbp]
  \centering
  \includegraphics[width=0.6\textwidth]{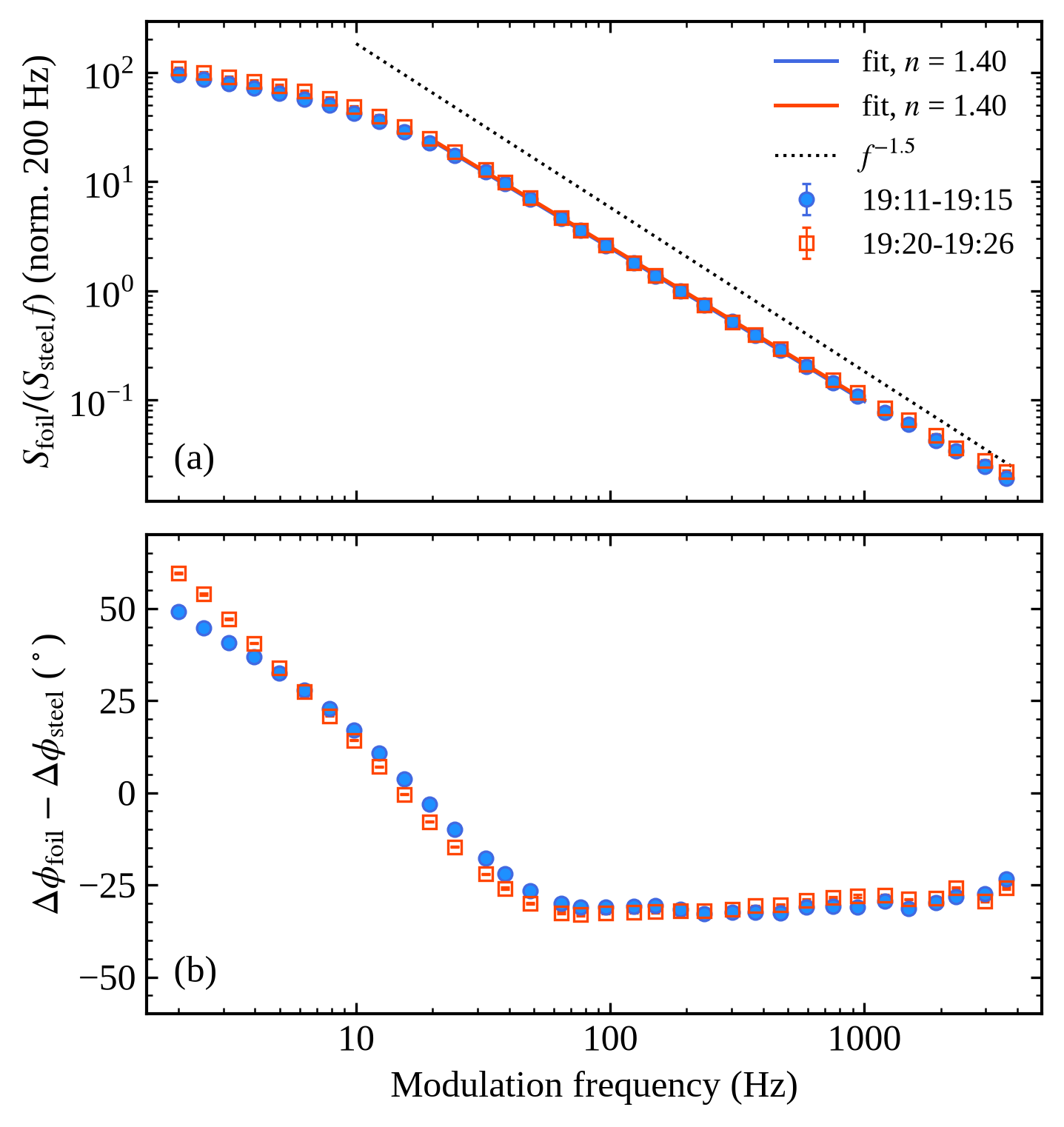}
  \caption{Aluminium foil in the open photoacoustic cell (OPC), two independent placements (medians of three sweeps each), referred to stainless steel 2.90~mm measured on the same day (mean of five placements). (a)~$S_\mathrm{foil}/(S_\mathrm{steel}\,f)$, normalised at 200~Hz, with the power-law fits between 20~Hz and 1~kHz (lines) and an $f^{-1.5}$ guide (dotted). (b)~Phase relative to the steel.}
  \label{fig:alopc}
\end{figure}

A sample that is thermally thin over the whole range behaves differently. For a household aluminium foil (household foil, not measured; typical thickness 10--20~$\mu$m, so $f_c=\alpha/(\pi l^2)\gtrsim75$~kHz) in the OPC configuration, the thermal-diffusion signal is expected to fall as $f^{-3/2}$~\cite{Marquezini1991,Perondi1987}. The foil was measured and referred to stainless steel measured on the same day, which follows $f^{-1}$ and therefore plays the role of the calibration (Fig.~\ref{fig:alopc}). Two independent placements of the foil, each measured with three sweeps, give the same result. Between 20~Hz and 1~kHz the signal follows $f^{-n}$ with $n=1.40\pm0.02$ in both (the uncertainty covers the choice of fit range up to 2~kHz and of the calibration), close to the expected 3/2, and the phase relative to the steel is constant, $-31^\circ$ within $\pm2^\circ$ from 64~Hz to 1~kHz; the two shapes agree within 1--5~\% between 30~Hz and 1~kHz, and the sweeps of each placement within 2--3~\%. Above 1~kHz the slope decreases slightly ($n=1.28$ up to 3.8~kHz), as expected if the thermoelastic bending of the foil, which falls more slowly with frequency, starts to contribute~\cite{Rousset1983,Perondi1987}; below $\sim$20~Hz, where $\mu$ of aluminium exceeds 1~mm and approaches the radius of the chamber, the signal flattens as heat escapes laterally~\cite{Quimby1979}. For this measurement the cell was turned upside down, so that the beam reaches the foil from above without the folding mirror; the foil is attached to the cell with double-sided adhesive tape, in which a hole of the bore diameter (5~mm) was cut, and is covered by a piece of glass.

\begin{figure}[!htbp]
  \centering
  \includegraphics[width=0.6\textwidth]{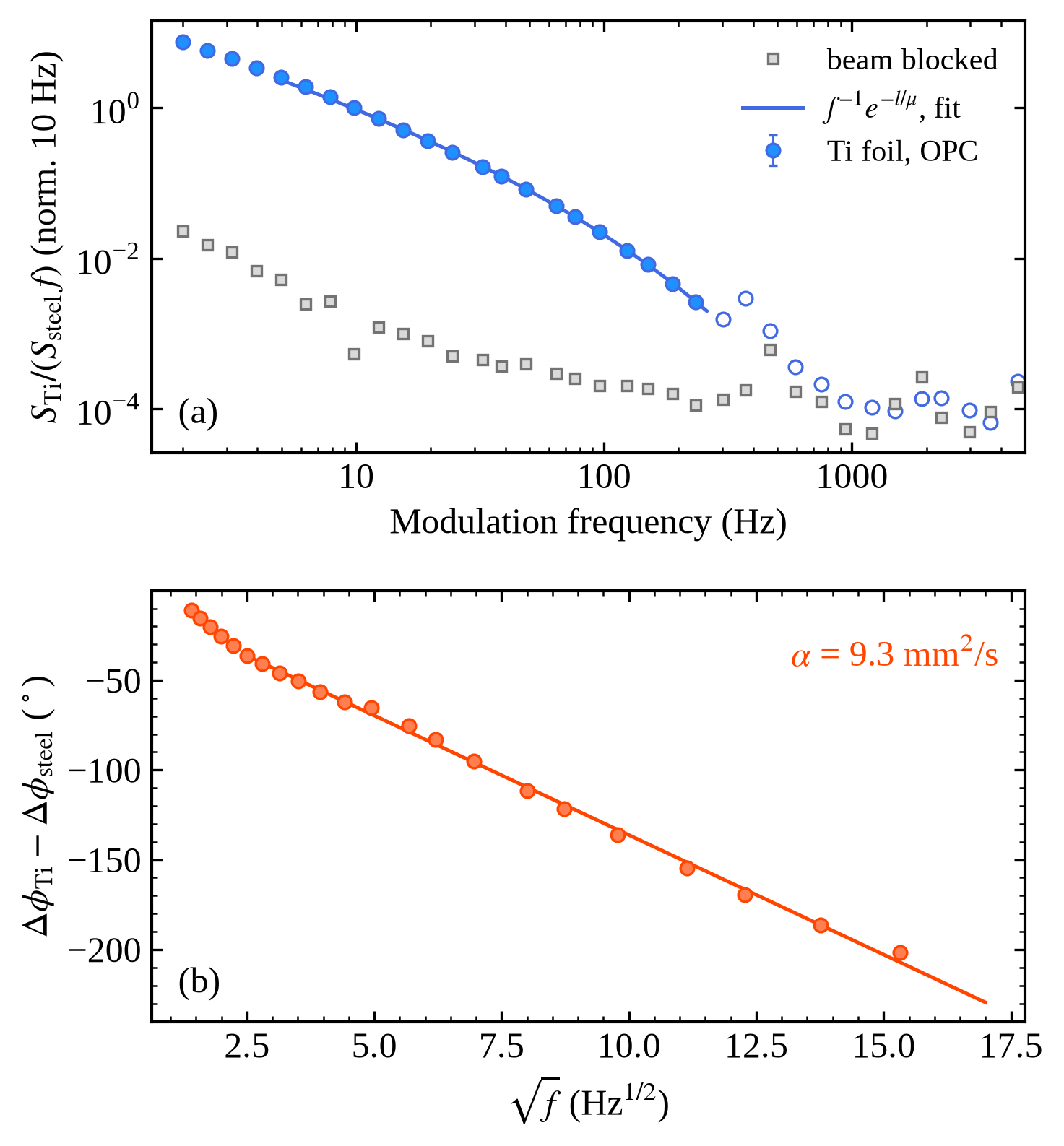}
  \caption{Ti foil (0.40~mm) in the open photoacoustic cell, median of three sweeps, referred to stainless steel 2.90~mm measured on the same day. (a)~$S_\mathrm{Ti}/(S_\mathrm{steel}\,f)$, normalised at 10~Hz (filled: signal-to-background ratio $\ge25$~dB; open: below it), the background measured with the beam blocked in the same units (squares), and the fit of $f^{-1}e^{-l/\mu}$ between 10 and 235~Hz (line). (b)~Phase relative to the steel against $\sqrt{f}$, with the linear fit between 10 and 235~Hz.}
  \label{fig:tiopc}
\end{figure}

The opposite case is a foil that is thermally thick over most of the range. In the OPC the heat then reaches the rear face attenuated by $e^{-l/\mu}$, so the signal of a thick foil is $S\propto f^{-1}e^{-l\sqrt{\pi f/\alpha}}$ and its phase lags by $l\sqrt{\pi f/\alpha}$, which is the basis of the OPC measurement of the thermal diffusivity~\cite{Perondi1987,Marquezini1991}. Figure~\ref{fig:tiopc} shows the 0.40~mm Ti foil of Fig.~\ref{fig:thin} measured in this way (three sweeps, referred to the same steel as the aluminium foil). Its signal is the weakest of this work, 9~mPa at 200~Hz (Table~\ref{tab:levels}), and between 2 and 300~Hz it falls by 3.4 decades; even so, it is 54~dB above the background with the beam blocked at 2--30~Hz, 46~dB at 30--100~Hz and 31~dB at 100--300~Hz, and the three sweeps agree within 3--4~\%. Up to 235~Hz, where the signal-to-background ratio is still above 25~dB, both the amplitude and the phase follow the thick-foil law: the phase is linear in $\sqrt{f}$ down to $-200^\circ$, and its slope gives $\alpha=9.3\pm0.3$~mm$^2$/s, while the amplitude gives 10.0~mm$^2$/s. Both are close to the diffusivity of commercially pure titanium ($\approx$9~mm$^2$/s~\cite{Touloukian1973}). Above $\sim$300~Hz only the background remains: the electrical pickup of the laser driver at the modulation frequency (Sec.~\ref{sec:res_noise}), which a dedicated driver circuit would reduce. Thus, without any change of gain, the instrument follows a signal over more than three decades of amplitude and recovers a thermal diffusivity from a signal that falls by more than three decades over the sweep. As for the aluminium foil, the Ti foil is attached with double-sided adhesive tape with a 5~mm hole and covered by a piece of glass.

\subsection{Films on a metal substrate}
\label{sec:res_films}

\begin{figure}[!htbp]
  \centering
  \includegraphics[width=0.6\textwidth]{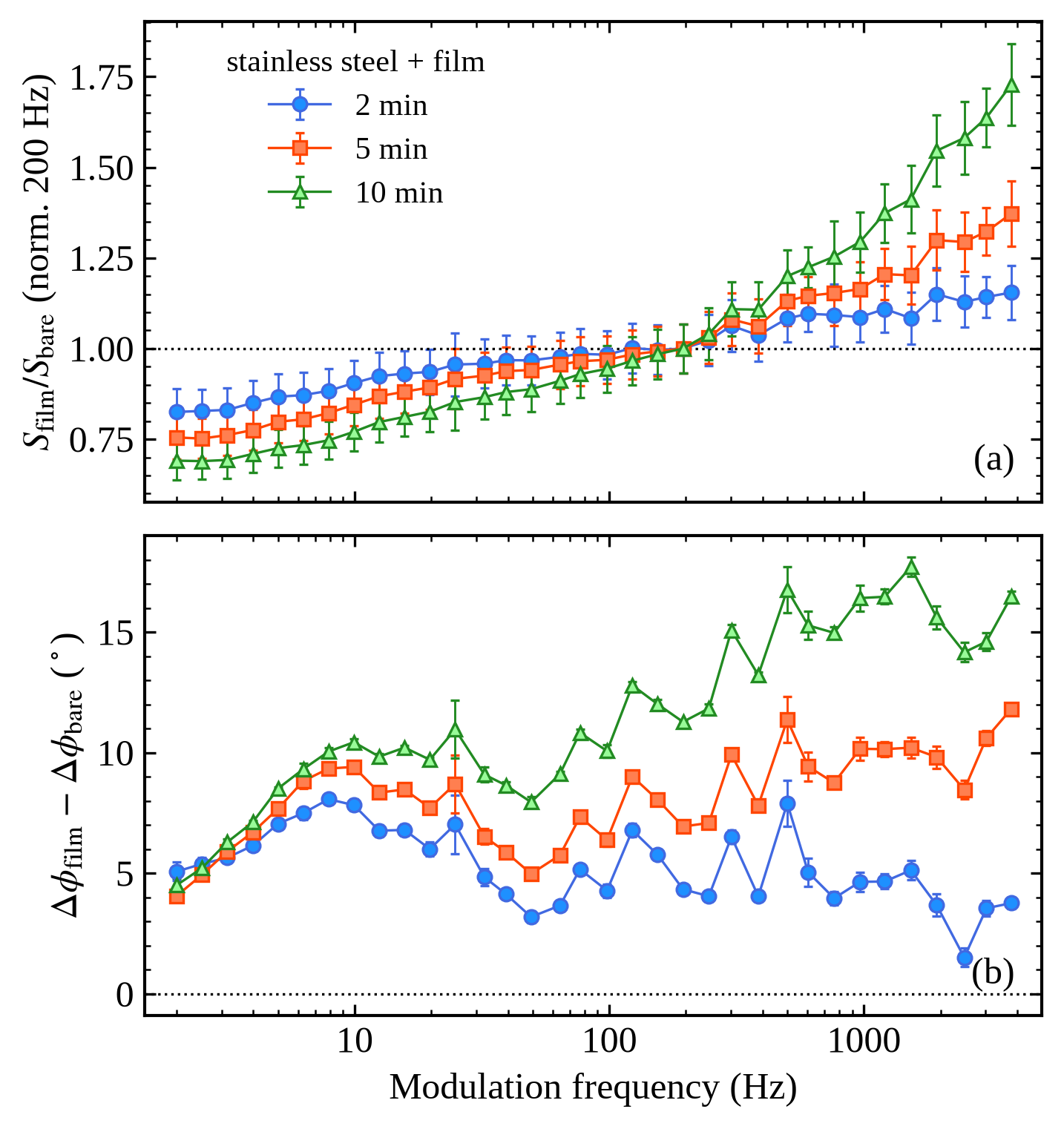}
  \caption{Films on stainless steel deposited for 2, 5 and 10~min, normalised by the bare substrate in the same cell assembly. (a)~$S_\mathrm{film}/S_\mathrm{bare}$, normalised at 200~Hz, and (b)~$\Delta\phi_\mathrm{film}-\Delta\phi_\mathrm{bare}$; the error bars combine film and bare substrate.}
  \label{fig:films}
\end{figure}

Films deposited for 2, 5 and 10~min on stainless steel were measured in the same cell assembly as the bare substrate, and their signal was divided by it, so that the calibration cancels (Fig.~\ref{fig:films}; the error bars are dominated by the bare substrate, which had a low optical reference). The ratio is no longer flat: it rises from low to high frequency, from 0.83 to 1.16 (2~min), 0.76 to 1.37 (5~min) and 0.69 to 1.73 (10~min), and at 1~kHz the phase is 5, 10 and 16$^\circ$ ahead of the bare substrate. Both the amplitude and the phase are ordered by deposition time, and the differences are several times larger than the placement uncertainty (Supplementary Fig.~S1), as expected for a coating with thermal properties different from those of the substrate~\cite{Fernelius1980,Mansanares1990}. Extracting the thickness or the thermal properties of the films would require a two-layer model, possibly with an interface resistance~\cite{Mansanares1990,Tominaga1988,Pichardo2001}, and independent knowledge of the films, which is beyond the scope of this work; the point here is that the instrument resolves differences of a few degrees between films of a few minutes of deposition.

\subsection{A polymer: black acrylic}
\label{sec:res_acrylic}

\begin{figure}[!htbp]
  \centering
  \includegraphics[width=0.6\textwidth]{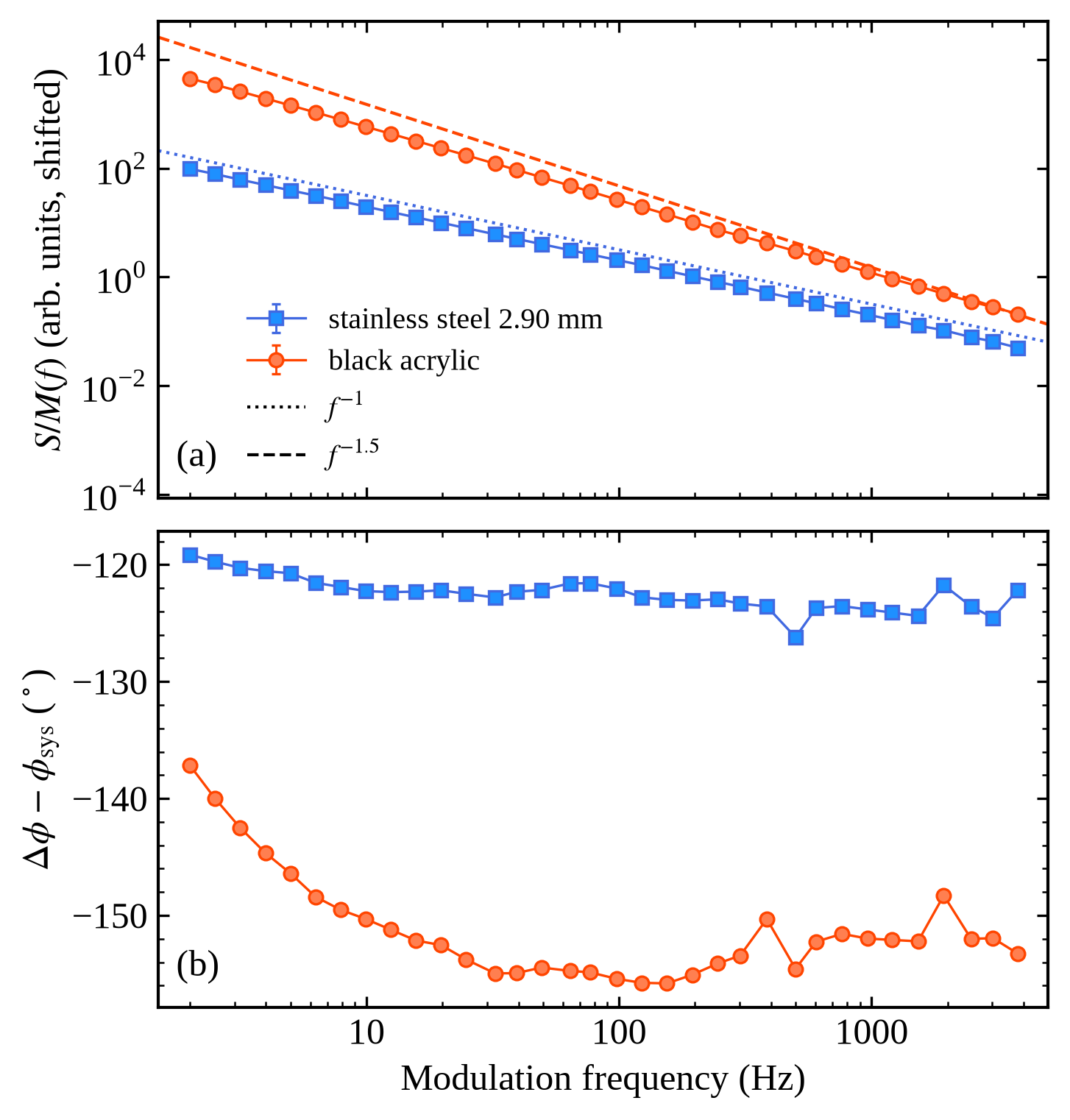}
  \caption{Black acrylic and stainless steel 2.90~mm in the same cell assembly, calibrated with the calibration of that assembly. (a)~Calibrated signal $S/M(f)$ (acrylic shifted vertically) with $f^{-1}$ and $f^{-1.5}$ guides; (b)~phase $\Delta\phi-\phi_\mathrm{sys}$.}
  \label{fig:acrylic}
\end{figure}

Black acrylic, a material of another class, was measured in the same cell assembly as a stainless-steel reference (Fig.~\ref{fig:acrylic}). While the metal follows $f^{-1}$ ($n=1.00$), the acrylic falls with $n=1.34$ between 10~Hz and 3.8~kHz and its phase is $30^\circ$ behind the metal above $\sim$30~Hz. The exponent lies between the limits of an opaque ($n=1$) and a transparent ($n=3/2$) thermally thick sample~\cite{Rosencwaig1976}, as expected for a dyed polymer whose optical absorption length is not much smaller than $\mu$ ($\mu\approx3$--$60~\mu$m between 3.8~kHz and 10~Hz for $\alpha\approx0.11$~mm$^2$/s~\cite{Assael2005,Arestegui2014}).

\section{Conclusions}
\label{sec:conclusions}

A single microcontroller board can replace the modulation source, the lock-in amplifier and the chopper controller of a photoacoustic setup for solids. Recording the optical reference and the acoustic signal with a common time base, and always using their ratio, removes the response of the laser driver, which in our laser falls by 20--24~\% and lags by $\sim$60$^\circ$ at 3.8~kHz, and gives a normalised signal stable to 0.025~\% in 1~s at low frequency. Because the same board can drive a mechanical chopper, the optical reference can be verified acoustically, without additional instruments. A calibration with two thermally thick metals removes the response of the microphone and cell from 2~Hz to 3.8~kHz and has to be repeated for every assembly of the cell, which takes two sweeps of a few minutes. With it, the instrument reproduces the $f^{-1}$ law of thick metals, the thermally thin--thick transition near $\alpha/(\pi l^2)$, the change from diffusion to thermoelastic bending in an open cell and the ordering of thin films by their phase. The present limits are the resonance of the microphone channel above 4~kHz, a coherent electrical pickup that reduces the signal-to-noise ratio to $\sim$25~dB above 3~kHz, and the dependence of the low-frequency response on the placement of the sample. A longer microphone channel or a resonant cell, a faster and better shielded laser driver, which would also extend the modulation to higher frequencies, and the extension to other photothermal techniques with the same board (thermal lens and mirror, mirage effect, time-resolved luminescence) are the next steps.

\section*{Data availability and code availability}
The firmware, the control and analysis software (SOI Controller), the hardware documentation and example data are available at \url{https://github.com/mbelancon/SOI} under the GNU General Public License v3.0 (GPL-3.0)~\cite{SOIrepo}. The data and the Python scripts that generate the figures of this article are available from the corresponding author upon reasonable request. The measurements were made with interface version 2.22 and firmware 2.7.1; the latest release of the software is v2.23.2~\cite{SOIrepo}.

\section*{Acknowledgements}

This work was supported by the Conselho Nacional de Desenvolvimento Cient\'{\i}fico e Tecnol\'ogico (CNPq), Brazil, through grants 304060/2023-2 and 408454/2024-5 (Instituto Nacional de Pesquisa e Inova\c{c}\~ao em Imagem Fotot\'ermica, INCT-INPIIF).

\bibliographystyle{elsarticle-num}
\bibliography{refs}

\clearpage

\section*{Supplementary material}

# Supplementary material for “An STM32-based device to control and process optical and acoustic signals: application to photoacoustic spectroscopy”


Lucas Arruda Silva, Leoncio de Mello,
Gustavo Vinicius Bassi Lukasievicz, Leandro Silva Herculano,
Luis Carlos Malacarne, Mauro Luciano Baesso,
Marcio Nakaura, Marcelo Sandrini, Marcos Paulo Belançon


This document gives the technical description of the instrument (hardware, firmware, chopper control) and of the analysis methods (lock-in, sweeps, calibration, models, mechanical-modulator noise) that is summarised in the main text.

## S1 Instrument: technical details

### S1.1 Overview and hardware

The instrument is a dual-channel lock-in photoacoustic spectrometer built around a single low-cost microcontroller board (WeAct Black Pill with an STM32F411, ARM Cortex-M4F clocked at 84 MHz from a 25 MHz crystal; the same firmware runs on the pin-compatible STM32F401). Figure 1 of the main text shows the system. The board performs three tasks simultaneously: (i) it modulates the excitation laser; (ii) it digitises the optical intensity with a photodiode that samples the beam; and (iii) it digitises the acoustic signal generated in the photoacoustic cell. Both digital streams are sent to a computer over a single USB 2.0 full-speed link, where all demodulation and analysis are performed in software. No external lock-in amplifier, function generator or oscilloscope is needed.

**Excitation.** The laser (a low-cost diode module, 520 nm in the measurements reported here) is driven through a driver stage controlled by the PWM output of timer TIM1 (5 kHz carrier, 0.1 % duty resolution, 0–100 % power). The on/off modulation is a 50 % square wave generated by the interrupt of timer TIM4, which has the highest interrupt priority to avoid edge jitter. The modulation frequency can be set from 0.1 to 5000 Hz (95 ns resolution above 100 Hz). In the measurements reported here the duty cycle was kept at 100 %, so that the laser is continuously on during the on half-period and the 5 kHz carrier does not contaminate the signal. A 1 kΩ series resistor protects the board from the driver input.

**Optical reference.** A transimpedance photodiode (OPT101, Texas Instruments; 14 kHz bandwidth with the internal 1 MΩ resistor) samples part of the beam and is read by the

12-bit ADC of the microcontroller at 200 kS/s, triggered by a hardware timer and transferred by DMA, without CPU intervention. The laser state at each sample is stored in the same data word, so that the optical stream carries its own phase reference. The OPT101 signal is proportional to the incident optical power and is used to normalise the acoustic signal.

**Acoustic detection.** The photoacoustic signal is detected by a digital MEMS microphone (INMP441, TDK InvenSense) read through the I2S interface of the microcontroller at exactly 48 kHz and 24 bits. The I2S clock is generated by a dedicated PLL from the same crystal that clocks the ADC, so that the two channels share a common time base. Because the microphone outputs a digital bitstream, the acoustic channel is insensitive to electromagnetic pickup in the wiring. The microphone has a high-pass roll-off at low frequency (nominal $-3$ dB point at 60 Hz); in the cell the measured response is flat within 1 dB down to $\approx 10$ Hz and falls below it by an amount that also depends on the sealing of the sample. Both are corrected by the calibration described in Sec. S2.3.

**Photoacoustic cell.** The cell is machined in an aluminium block of $21 \times 23.3 \times 16$ mm. The chamber is a cylindrical bore 5 mm in diameter through the 16 mm thickness of the block ($V \approx 314\ \mathrm{mm}^3$), closed on one side by a 1 mm glass slide used as window; the sample closes the cell opposite to the window. A channel 1 mm in diameter crosses the block at mid-length of the chamber: on one side it connects the chamber to the microphone through 8 mm of channel, and on the other side it ends in an equalisation hole, kept closed during the measurements. The MEMS microphone board is screwed to the face of the block (two M2.5 holes) with the sound port at the end of the channel, without a separate microphone chamber. The channel and the small air volume in front of the microphone (sound port, hole in the board and gap to the block, a few $\mathrm{mm}^3$) form an acoustic side branch. Its resonance, estimated for a channel of 8 mm loaded by an end volume $V_m$ from $\tan(kL_{\mathrm{eff}}) = A/(kV_m)$, with $A$ the channel cross-section and $L_{\mathrm{eff}}$ its length with end correction, is 6.2, 5.2 and 4.8 kHz for $V_m = 5$, 8 and 10 $\mathrm{mm}^3$, while the Helmholtz resonance of the chamber with the channel open to the outside would be at $\approx 0.95$ kHz and the first longitudinal mode of the chamber at $\approx 10.7$ kHz. The measured response agrees with the side-branch resonance: the calibration function $M$ rises above 1 kHz (Fig. 3b of the main text), by factors of 1.35, 1.67 and 2.70 at 3.03, 3.79 and 4.76 kHz relative to 1 kHz. These values follow the low-frequency tail $[1 - (f/f_0)^2]^{-1}$ of a resonance at $f_0 \approx 5.9$–6.0 kHz at all three frequencies; $Q$ is not determined by these data. A longer channel or a larger end volume lowers $f_0$. Below about 1 kHz the cell is not resonant, and the measured response follows the high-pass roll-off of the microphone and of the sealing at low frequency. The resonance itself was not measured: the sweeps stop at 4757 Hz, where $M$ already reaches 2.9. In the conventional configuration the sample seats on a silicone sheet that seals the chamber. Because the response depends on the channel and on the sealing, the cell is calibrated as mounted (Sec. S2.3). The sample is always pressed against the cell by a backing surface (black acrylic in the conventional configuration); in the OPC configuration it is attached to the cell with double-sided adhesive tape, with a hole of the bore diameter, and covered by a glass slide. The output of the laser module can reach about 200 mW in continuous operation. The optical power at the sample was not measured, because the photoacoustic results use only the ratio $S$ between the acoustic and optical signals, in which it cancels.

## S1.2 Firmware and synchronisation

The firmware is written in C with the STM32Cube HAL and the ST USB Device library (CDC class). The optical channel is not oversampled in the microcontroller: every ADC sample (12 bits) is sent to the computer, together with the laser state, so that the amount of averaging can be chosen in software without reprogramming the board. The two streams are sent as CRC-protected packets with a sequence number, which allows the receiver to detect lost samples; the total data rate is approximately 550 kB/s, about half of the throughput measured for this hardware.

Phase synchronisation between the two channels is obtained as follows. When the modulation frequency is changed, the modulation timer is configured but kept stopped; at the next I2S DMA interrupt the firmware waits for the start of a new I2S frame and starts the timer at that instant. The index of that I2S frame is sent to the computer in a *modulation marker*. The microphone lock-in uses this index as its phase origin, so that the phases measured by the optical and acoustic channels refer to the same instant, namely the rising edge of the laser. Interrupt latency therefore does not enter the measured phase.

## S1.3 Control and analysis software

The instrument is operated from a desktop application (SOI Controller, Python with NumPy/SciPy for processing and PyQt with pyqtgraph for the user interface). The application (i) detects and configures the board; (ii) runs the two lock-in amplifiers (Sec. S2.1); (iii) executes automatic measurement sequences (frequency, power and time sweeps, with repetitions, shuffled order, warm-up wait and exclusion of frequency bands around the mains harmonics and known noise sources); (iv) calibrates the microphone and cell (Sec. S2.3); (v) fits physical models to the measured amplitude and phase (Sec. S2.4); and (vi) stores every measurement as a text file with a self-describing header together with a figure. When no board is connected the application switches to a simulated signal source with the same data path, which allows the software to be tested and demonstrated without hardware. The sweeps can also be run from the command line, without a window, with the same code. The firmware, the application, the documentation and the example data are open source and available in a public repository [1], under the GNU General Public License v3.0.

## S1.4 Modulation by an external mechanical chopper

Besides the electronic modulation of the laser, the instrument can work with the beam modulated outside the board (for example, by a mechanical chopper), with the source on continuously. In this mode the OPT101 sees the beam after the chopper, and the frequency is found as the largest peak of the OPT101 spectrum inside a search range and followed by a second-order digital phase-locked loop running on the OPT101 signal itself. The phase of this loop is the reference of both lock-in amplifiers. The alignment between the optical and acoustic streams is obtained with a “beacon”: the board keeps the laser output low and toggles only the reference bit at 1 Hz, and the edges of this bit in the optical stream and the I2S marker identify the same instant with sub-microsecond uncertainty. Errors of the reference (filter delay, chopper jitter, threshold) cancel in the normalised quantities defined in Eq. (S3), so the loop only has to keep the frequency inside the bandwidth of the lock-in.

The chopper built for the instrument is a perforated disc (84 mm in diameter, rings of 2, 10 and 50 holes) mounted on a four-wire PC cooler, so that the modulation frequency is $f = N\,\mathrm{rpm}/60$ for a ring of $N$ holes; with the 50-hole ring the cooler covers 0.67–4.6 kHz (806–5568 rpm). The board drives the cooler with a 25 kHz PWM signal (timer TIM9, duty resolution 1/3360) and measures its speed with a tachometer input (timer TIM5, 32-bit capture at 84 MHz on the falling edge of the tachometer signal, two pulses per revolution, 8-sample input filter), evaluated every 250 ms as $\mathrm{rpm} = 60\,N_p f_t/(2\,\Delta t)$, where $N_p$ is the number of pulses, $f_t = 84$ MHz and $\Delta t$ the captured interval in ticks. The speed is regulated in closed loop by a discrete PID controller executed every 250 ms, with the derivative acting on the measurement,

$$u_k = I_k + K_P e_k - K_D\,(\mathrm{rpm}_k - \mathrm{rpm}_{k-1}), \qquad I_k = I_{k-1} + K_I e_k, \tag{S1}$$

where $e_k$ is the difference between the target and the measured speed, with $K_P = 0.040$, $K_I = 0.010$ and $K_D = 0.020$ (duty in % per rpm, per rpm per step and per rpm, respectively), conditional anti-windup (the integral only advances outside saturation or when leaving it) and a duty limited to 5–100 %. The gains were chosen in a simulation with a first-order plant (rise time constant ≈0.5 s, fall ≈0.95 s), which reduced the settling time of a 2 % step from 9.4 to 4.5 s and the overshoot from 38 to 4 % in the worst case. Because the disc has a large inertia and no braking, large speed changes are made by the application in two phases before the loop is closed: going down, the duty is set to zero until the predicted speed reaches the target; going up, the duty taken from an rpm-to-duty table is applied in open loop up to 98 % of the target. The firmware PID then starts with its integrator at the table duty. The table is corrected from the steady duty in closed loop and kept between sessions. With this scheme a change between 1000 and 5000 rpm settles within ±0.5 % in 3–6 s with a peak error below 1 %. In a sweep each point waits until the speed is settled and the OPT101 frequency is within 2 % of the requested one before the usual settling of the lock-in. In the self-diagnosis of the light modulation (main text, stainless steel 2.90 mm, 10-hole ring 141–877 Hz and 50-hole ring 752–4670 Hz, medians of three sweeps) the OPT101 amplitude with the chopper is flat within 1 % up to 1.4 kHz and varies by up to 15 % above it, where the speed of the disc is less stable: the speed is not logged per point, but the OPT101 amplitude, which depends on it through the overlap of beam and holes, fluctuates by 0.05–0.1 % during a point below 1.4 kHz and by about 1 % above (drifts of up to 12 % within a point); above ∼2 kHz the OPT101 and the microphone fall in the same proportion (within 2 % rms), so these are real changes of the light modulation, and they cancel in $S$ (Fig. S3).

# S2 Methods: technical details

## S2.1 Digital lock-in detection

Both channels are demodulated by software lock-in amplifiers. For a channel $x[n]$ sampled at $f_s$ and a reference at frequency $f$ and phase $\theta[n]$, the in-phase and quadrature components are

$$X = \mathrm{LP}\{x\cos\theta\}, \qquad Y = \mathrm{LP}\{x\sin\theta\}, \tag{S2}$$

with magnitude $R = \sqrt{X^2 + Y^2}$ (scaled to the amplitude of the fundamental) and phase $\phi = \mathrm{atan2}(Y, X)$. The low-pass filter is two cascaded single-pole sections with time constant $\tau$ (equivalent noise bandwidth $1/(8\tau)$ for two poles), and the DC component is

removed by a single-pole high-pass filter whose cut-off follows the modulation frequency. Optional notch filters remove the 60 Hz mains and its harmonics up to 1.5 kHz.

*Optical channel.* The raw 200 kS/s stream is averaged over $N_{\mathrm{os}}$ consecutive samples (default 16, 12.5 kS/s) before demodulation. The reference is a software phase-locked loop locked to the edges of the laser-state bit; its gains are $K_p = 0.05$ and $K_i = K_p^2/4$, the frequency excursion is limited to $\pm 5$ % of the nominal value, and the loop is declared unlocked if the mean phase error exceeds 1.1 rad. The attenuation of the fundamental caused by the averaging, $\sin(\pi f N_{\mathrm{os}}/f_{s0})/[N_{\mathrm{os}} \sin(\pi f/f_{s0})]$ with $f_{s0} = 200$ kHz, is divided out of $R$.

*Acoustic channel.* The reference is numerical: the phase is computed from the I2S sample index and the modulation marker sent by the firmware, so no loop is needed. The lock-in output is produced in blocks of 2400 samples (20 points/s).

The two channels have independent filters, but share the same reference instant. The quantities used in all the analyses are

$$S(f) = \frac{R_{\mathrm{mic}}(f)}{R_{\mathrm{opt}}(f)}, \qquad \Delta\phi(f) = \phi_{\mathrm{mic}}(f) - \phi_{\mathrm{opt}}(f), \tag{S3}$$

that is, the photoacoustic signal normalised by the optical power and its phase relative to the light. This normalisation cancels, to first order, slow fluctuations of the laser power and errors of the common reference. The signal-to-noise ratio of each point is estimated as $\mathrm{SNR} = 20 \log_{10}(|\langle Z \rangle|/\sigma_Z)$, with $Z = X + iY$ and $\sigma_Z$ the standard deviation of the lock-in output over the last $10\tau$.

## S2.2 Frequency sweeps and adaptive time constant

A frequency sweep sets the modulation frequency to each value of a logarithmic (or linear) grid and, after a wait, averages the lock-in output. Frequencies that are multiples of 60 Hz and frequency bands of known acoustic noise sources are moved or excluded. Before the first point the laser is kept on for a warm-up period, because the local heating of the sample under the beam produces a slow drift of $S$ that is largest at low frequency. The sweeps can be repeated and run in ascending, descending or shuffled order; with several repetitions the point-wise median is stored.

With a fixed time constant, the wait is $9\tau$ and the average lasts $\tau$. In the *adaptive* mode the time constant is chosen at each point from the measured fluctuation of $S$. The fluctuation $\sigma_S$ of $S$ (and of $\Delta\phi$, in radians) during the average is measured; because it scales as $\tau^{-1/2}$, the next point uses

$$\tau_{k+1} = \tau_k \left( \frac{0.7\, p}{\sigma_S} \right)^2, \tag{S4}$$

where $p$ is the target precision (default 2 %), limited between about three modulation periods and a maximum $\tau_{\mathrm{max}}$ (default 1 s); the estimate is the median of the last three points. If $\sigma_S > 2p$ the point is measured again with a larger $\tau$ (at most twice). Each point waits $7\tau$ and averages over $\max(1\ \mathrm{s}, 3\tau)$.

## S2.3 Microphone and cell calibration

The measured signal is the product of the response of the sample and the response $H(f)$ of the microphone and cell (microphone filter, resonance of the chamber, leaks, electronic

delay). For an opaque, thermally thick sample $A$ measured in the cell,

$$S_A(f) = K_A\, H(f)\, f^{-n}, \qquad n = 1, \tag{S5}$$

where $K_A$ is a complex constant of the sample. We calibrate $H(f)$ with two reference samples $A$ and $B$ of different thermal diffusivity (AISI 316L stainless steel and brass; $\alpha$ differing by a factor of about 8), measured in the same cell assembly. In the ratio $S_A/S_B = K_A/K_B$ the function $H(f)$ cancels, so a ratio that is constant in amplitude and phase over a frequency range verifies, without any theoretical curve, that both samples are in the expected regime. The range is accepted if it spans at least one decade with $|\text{slope}| \leq 0.15$, amplitude deviation $\leq 1.5$ dB rms and phase deviation $\leq 10^\circ$ rms. The calibration function is the geometric mean

$$M(f) = \sqrt{S_A S_B}\, f^{\,n}, \tag{S6}$$

normalised in the flat range, and the system phase is the mean of the two $\Delta\phi$ minus its value in the flat range. The calibrated data are $S/M(f)$ and $\Delta\phi - \phi_{\text{sys}}$. A single reference is not enough, because a reference that does not follow $f^{-n}$ cannot be distinguished from a non-flat system. The calibration is valid only for its assembly of the cell; it must be repeated whenever the cell is reassembled.

The calibration used in this work was made with stainless steel (2.90 mm thick) and brass (6.50 mm thick) measured one after the other with direct laser modulation from 2 to 4757 Hz (35 points, PWM 100 %, adaptive time constant with 2 % target precision, pointwise median of three sweeps). The ratio of the two references is constant within 0.9 dB rms and $3^\circ$ rms over the whole range (3.4 decades), with a slope of $-0.04$, and the flat range of $M$ ($\pm 1$ dB) is 9.9–1931 Hz. The last point (4757 Hz) lies on the flank of the channel resonance ($M = 2.9$) and is not used: the data are shown up to 3.8 kHz. The calibration file is `CAL_Inox-Latao_microfone_Camara_2_4757Hz_20261215_091422.csv`. The calibration is shown in Fig. 3 of the main text. The samples of the second assembly (thin foils, black acrylic) were measured in a second assembly of the cell, calibrated in the same way with stainless steel and brass: ratio constant within 0.27 dB and $2.3^\circ$ rms, flat range of $M$ 9.9–1915 Hz. Between the two assemblies $M$ changes by 2.5 % rms and $\phi_{\text{sys}}$ by $5.7^\circ$ rms (up to $17^\circ$).

## S2.4 Models fitted to the data

The calibrated amplitude and phase can be fitted with models of the photoacoustic effect for the open-cell geometry (light from outside, microphone behind the sample), with $x = \sqrt{f/f_1}$ and characteristic frequency $f_1 = \alpha/(\pi L^2)$ for a sample of thickness $L$ and thermal diffusivity $\alpha$. The thermal diffusion length is $\mu = \sqrt{\alpha/(\pi f)}$, and a sample is thermally thick when $L \gtrsim 2\mu$ at the lowest frequency. The models available are: a power law $S \propto f^{-n}$ (the Rosencwaig–Gersho result for an opaque, thermally thick sample inside a closed cell is $n = 1$, and $n = 3/2$ for a transparent, thermally thick one [2, 3]); thermal diffusion through a slab, $S \propto f^{-1/2}/[\sigma L \sinh(\sigma L)]$ with $\sigma L = (1 + i)x$; thermoelastic bending, $S \propto f^{-1}[(1 - 1/x) + i/x]$ [4]; and the resonance of the cell,

$$S \propto e^{i(\varphi_0 - 2\pi f t_d)} \left[ \frac{f_0^2}{f_0^2 - f^2 + i f f_0/Q} + b\, e^{i\beta} \right], \tag{S7}$$

which gives the resonance frequency $f_0$ and quality factor $Q$ (see also Ref. [5] for acoustic resonators in photoacoustics). Amplitude and phase constants are free parameters, and

when $L$ is given the thermal diffusivity is obtained as $\alpha = \pi f_1 L^2$. In this work only the power law is fitted; for the open cell the diffusion through the foil is shown in its thick-slab limit, amplitude $e^{-x}$ and phase $-x$ (Fig. 8 of the main text). The other models are listed because they are available in the software.

## S2.5 Noise and stability

The noise and stability measurements (Allan deviation, laser-off floor and beam-blocked background) are described in the main text. The linearity with the laser power was checked with 90-s series at 203 and 3800 Hz with the PWM duty from 10 to 100 % in shuffled order, two passes per frequency, with a reference at 100 % after every third point (Fig. S2).

# S3 Supplementary results

Figure S1 shows the reproducibility after placing the sample again. The standard deviation between the five placements is 0.7 % in shape between 0.1 and 1 kHz, 2.0 % at 1–4.7 kHz, 2.3 % at 30–100 Hz, 5.2 % at 10–30 Hz and 11.5 % at 2–10 Hz, and 3.2 % in level at 0.1–1 kHz; in phase it is 0.8° above 1 kHz, 1.1° at 0.1–1 kHz and 2–3.5° below 30 Hz. Placement 4 departs most (+25 % and $-6°$ at the lowest frequencies), so the low-frequency response depends on how the sample seats on the cell. Within one placement the median of three sweeps varies by 0.3–1.5 % in amplitude and 0.02–0.3° in phase, and opening and closing the equalisation hole changes the signal by ≤1 % and ≤0.6°; removing and placing the sample again changes the low-frequency response much more; this placement uncertainty, not the calibration, limits comparisons between samples at low frequency. In the linearity test (Fig. S2) the fitted slopes are 1.06 at 203 Hz and 1.01 at 3800 Hz; at 203 Hz $S$ rises steadily by 10 % from 40 to 100 %, in the same way in both passes, so it is not a drift, while at 3800 Hz it stays within 5 % (the 30 % point, +19 %, is close to the laser threshold). The driver changes the phase of the light by up to 28° at 3800 Hz, while $\Delta\phi$ stays within 0.8° from 40 to 100 % and within 4° at 30 %. In three of the 40 series of Fig. S2 the microphone phase jumped by 51–159° for the whole series with normal amplitude, a constant phase offset of unknown origin; those phases are not used. Figure S3 shows the light modulation with the mechanical chopper. Both the OPT101 and the microphone are flat within 1–2 % up to 1.4 kHz, and above ∼2 kHz both fall by up to 15 % in the same proportion (2 % rms): the light reaching the sample changes, the OPT101 follows it, and the drop cancels in $S$; its cause (beam size against hole width, wobble of the disc or vibration of the cooler) was not investigated.

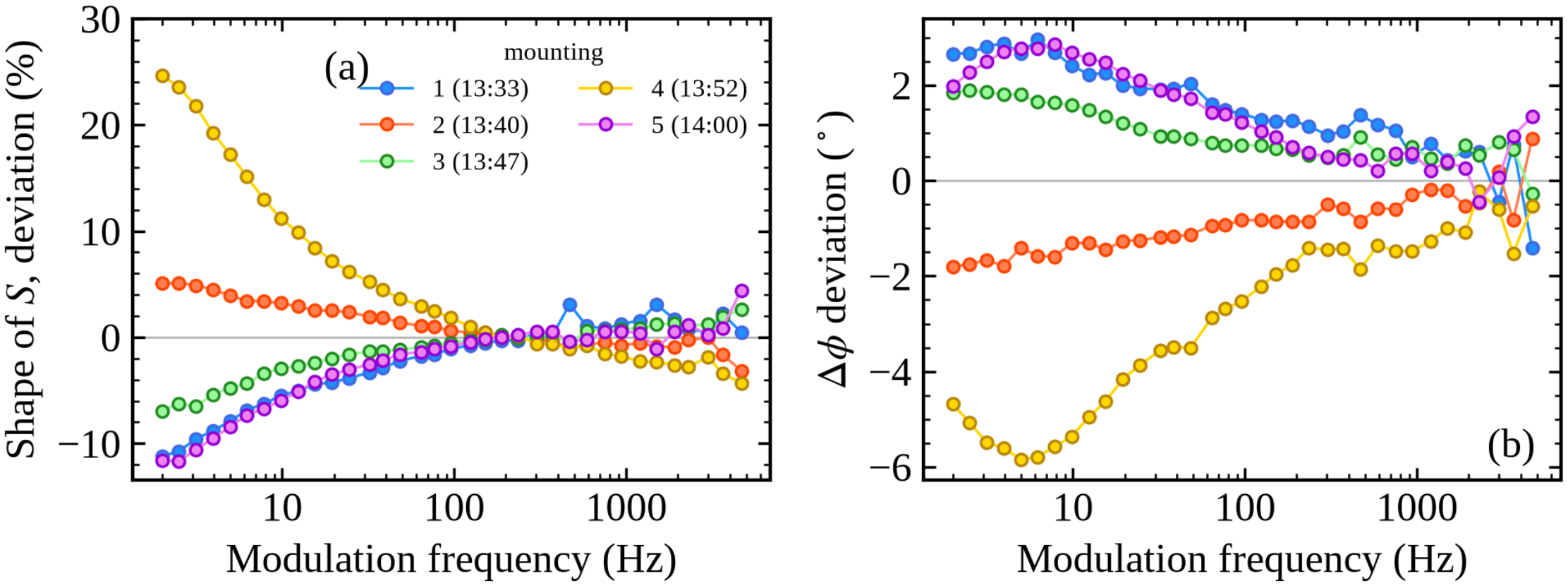



Figure S1: Reproducibility after remounting: stainless steel 2.90 mm removed and placed again five times in cell V2, each placement a median of three sweeps, 2–4664 Hz, direct modulation. (a) $S$ of each placement, normalised to its own mean between 100 and 1000 Hz, relative to the mean of the five (shape only). (b) $\Delta\phi$ of each placement minus the mean of the five.

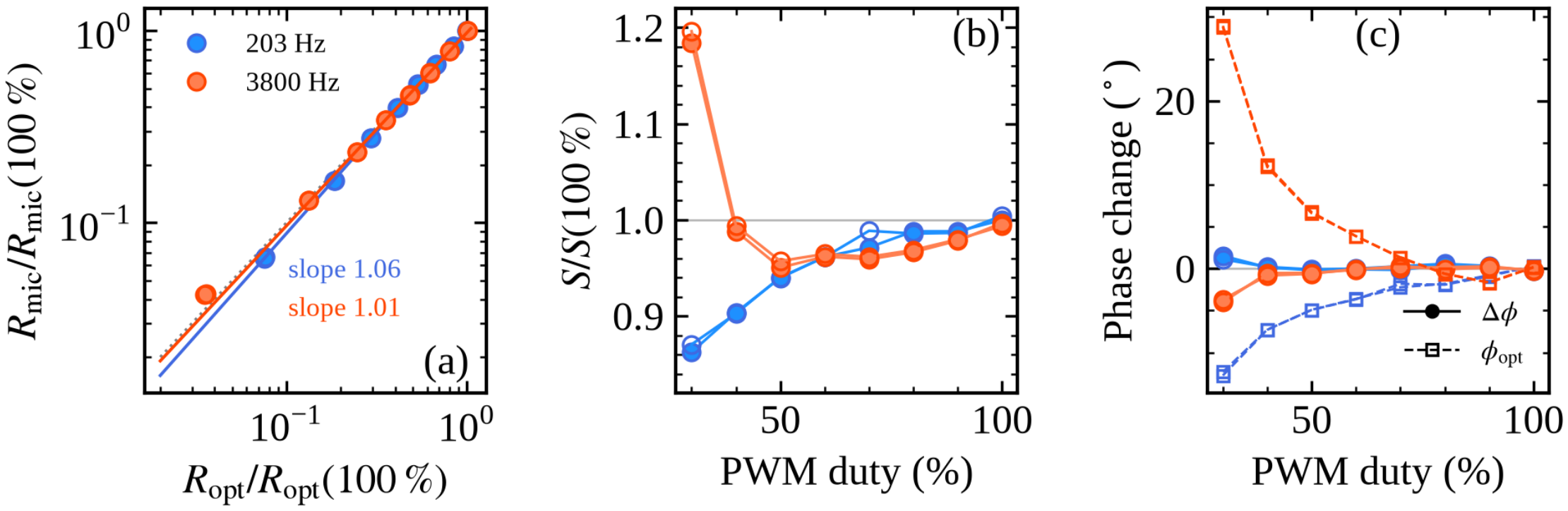



Figure S2: Linearity with the laser power, stainless steel 2.90 mm: 90-s series ($\tau = 1$ s) at 203 and 3800 Hz, PWM duty in shuffled order, two passes (filled and open symbols), referred to a 100 % reference interpolated in time. (a) Microphone amplitude against OPT101 amplitude, both relative to 100 %, with power-law fits for 40–100 % (dotted: slope 1). (b) $S$ relative to 100 %. (c) Changes of $\Delta\phi$ (filled) and of the OPT101 phase (open). Phases of the three series with a synchronisation fault are not shown.

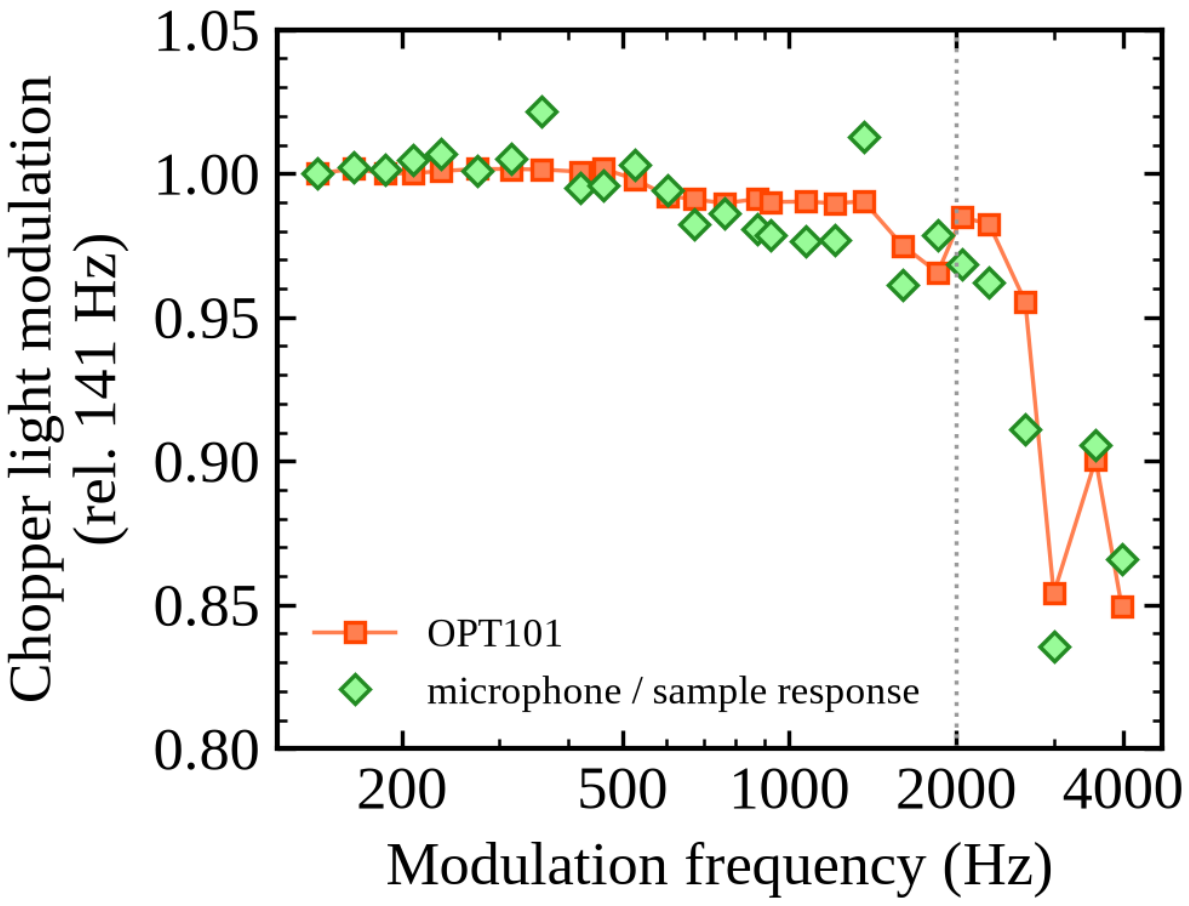


Figure S3: Light modulation with the mechanical chopper, stainless steel 2.90 mm, laser on continuously (10-hole ring 141–877 Hz and 50-hole ring 752–4670 Hz, joined in their overlap; medians of three sweeps), relative to 141 Hz. Squares: OPT101. Diamonds: microphone signal divided by the response of sample and cell measured with direct modulation in the same placement, which does not use the OPT101 of the chopper sweep. Dotted line: 2 kHz.


\end{document}